\documentclass[preprint,12pt,authoryear]{elsarticle}
\usepackage{amsbsy}
\usepackage{mathrsfs}
\usepackage{amsthm}
\usepackage{color,graphics,subfigure}
\usepackage{pifont}
\usepackage{natbib}
\usepackage{geometry}
\usepackage{graphicx}
\usepackage[percent]{overpic}
\usepackage{booktabs}
\usepackage[colorlinks=true,
            linkcolor=blue,
            citecolor=blue,
            urlcolor=blue]{hyperref}
\usepackage{float}
\usepackage{placeins}
\usepackage{hyperref}
\usepackage[fleqn]{amsmath}
\usepackage{color}
\usepackage{lineno}
\usepackage{bm}
\numberwithin{equation}{section}

\begin{document}
	\title{Tuning elastic waves in pre-stressed
compressible periodic metastructures}
	
	\author[add1]{Chongqing Li}
    \author[add2]{Yibin Fu}
	\author[add1,add3]{Yang Liu\corref{cor1}}
    \ead{tracy\_liu@tju.edu.cn}

	\address[add1]{Department of Mechanics, School of Mechanical Engineering, Tianjin University, Tianjin 300350, China}
    \address[add2]{School of Computer Science and Mathematics, Keele University, Staffordshire ST5 5BG, UK}
    \address[add3]{National Key Laboratory of Vehicle Power System, Tianjin 300350, China}

	\cortext[cor1]{Corresponding author.}
	

\begin{abstract}
We investigate wave dispersion in a pre-stressed metastructure composed of two periodically arranged compressible materials. This configuration provides a paradigmatic model for understanding how pre-stress, material contrast, and geometry jointly determine the dynamic response in soft metastructures. A continuum model for small-amplitude in-plane waves is developed within the framework of nonlinear and incremental elasticity. Combining Fourier expansion with Floquet-Bloch theory yields a semi-analytical formulation of the dispersion relation. The framework is then applied to a two-material neo-Hookean unit cell, for which we identify the compatibility restrictions required for a piecewise homogeneous pre-deformation. The predicted dispersion curves are validated against finite element simulations over a wide range of material, geometric, and pre-stretch parameters. Parametric studies reveal how the density ratio, modulus ratio, length ratio, aspect ratio, and pre-stretch tune the dispersion branches, and critical parameter values corresponding to degeneracy points are determined. For material combinations that do not strictly satisfy the compatibility conditions for a piecewise homogeneous pre-deformation, an effective thickness approximation is introduced and numerically assessed. The proposed framework clarifies how finite deformation and material heterogeneity influence wave propagation and provides a theoretical basis for designing mechanically tunable periodic metastructures.
\end{abstract}
	

\maketitle  
\section{Introduction}

Periodic elastic structures enable control of wave propagation by tailoring their geometry and the spatial distribution of stiffness and mass density \citep{hussein2014dynamics}. A prominent feature of their dispersion relations is the emergence of band gaps, defined as frequency intervals in which no propagating Bloch modes exist. Wave propagation in periodic media has attracted sustained interest across the mechanics and physics communities \citep{sun1968continuum,nayfeh1995wave,bedford2023introduction}. The development of phononic crystals and elastic metamaterials has extended these ideas to multidimensional architectures, complete band gaps, and local resonance \citep{sigalas1992elastic,kushwaha1993acoustic,liu2000locally,meng2023theoretical}, supporting potential applications in vibration isolation, acoustic filtering, sensing, and wave guidance. Interest has also expanded to topological wave phenomena and their tunability, opening further possibilities for controlling elastic wave transport \citep{wang2015topological,wang2020tunable}.

A simple yet representative periodic structure consists of two materials arranged in an alternating sequence. The classical analysis of \citet{rytov1956acoustical} established a theoretical foundation for understanding wave dispersion and band gaps in periodic layered media. Periodic beams provide a convenient setting for examining these phenomena. Euler-Bernoulli and Timoshenko theories have been used to predict flexural dispersion and stop bands in structures with periodically varying material properties, supports, or attachments \citep{mead1986new,lee1990flexural,lee1992flexural,ding2020flexural}. Local resonators introduce additional attenuation mechanisms \citep{yu2006flexural}, while the relationship between Bragg scattering and local resonance has been investigated using periodic beam models \citep{liu2012wave}. These reduced descriptions are useful within the limits of their kinematic assumptions. However, flexural models omit an independent extensional field, and their accuracy for higher-order modes depends on the treatment of shear deformation and rotary inertia. Consequently, a flexural stop band need not constitute a complete in-plane band gap when other propagating mode families are present. The applicability of beam theory also depends on the thickness relative to the wavelength, and a small thickness-to-period ratio does not ensure accuracy throughout the frequency range of interest.

For metastructures made of stiff materials and undergoing negligible deformation, wave propagation characteristics are largely determined by the material properties and prescribed geometry. Soft solids enable mechanical tuning through large deformations that modify both the geometry and the incremental elastic moduli. The theory of small motions superimposed on a finite deformation provides an established framework for relating wave propagation to the underlying equilibrium state and constitutive response \citep{ogden1997non,fu1999nonlinear,ogden2007incremental}. Within this framework, \citet{parnell2007effective} studied effective wave propagation in a pre-stressed nonlinear elastic composite bar. Related analyses have examined elastic waves in pre-stretched compressible bilayers \citep{kayestha2010time,liu2026wave}. For periodic laminates, \citet{galich2017elastic} investigated the effects of finite deformation on wave propagation and band gaps. These studies highlight the coupled geometrical and constitutive effects of loading and the need to determine a mechanically consistent equilibrium configuration before formulating the incremental wave problem.

Structural transformations provide further opportunities for tuning wave transmission in soft periodic systems. \citet{bertoldi2008mechanically} demonstrated mechanically triggered changes in phononic band gaps, while their subsequent work examined the relationship between wave propagation and instabilities in deformed elastomeric materials \citep{bertoldi2008wave}. \citet{wang2013effects} distinguished the contributions of geometrical and material nonlinearities to tunable dispersion. More recent work has combined finite deformation, magnetic actuation, and topology optimization to design longitudinal-wave band gaps in soft laminates \citep{alam2025design}. These developments motivate descriptions that account consistently for finite deformation while resolving the guided modes supported by structures of finite thickness.

The present study considers a compressible hyperelastic layer whose material properties vary periodically along the propagation direction and whose lateral surfaces are traction-free. This configuration brings together longitudinal periodicity, transverse confinement, and deformation-dependent elastic response. Existing studies of structural interfaces, elastically connected slender structures, and effective wave dynamics provide complementary descriptions of related systems \citep{bigoni2002statics,brun2010dynamics,karlivcic2021bloch,bellis2021effective}. For the present geometry, one of the central tasks is to retain the relevant in-plane modes while consistently relating their dispersion to the pre-deformed state. An additional issue concerns deformation compatibility. Perfect bonding, traction continuity, and the prescribed cell extension impose restrictions on a piecewise homogeneous pre-deformation. For compressible materials,  these restrictions generally prevent all material properties and stretches from being specified independently. In a recent study, \citet{fu2027wave} explored surface waves in periodic half-spaces composed of incompressible materials using Stroh formulism and the surface impedance matrix method. To maintain the piecewise homogeneous deformation in a unit cell, an additional surface traction is added. As a result, a natural question is whether at least one continuity condition at the interface can be relaxed while the same framework is still capable of predicting wave dispersion. In this work, we will also address this issue.

Motivated by these considerations, this paper develops a semi-analytical continuum model for small-amplitude in-plane waves in pre-stretched compressible hyperelastic layers with material properties that vary periodically along the propagation direction. The formulation combines incremental elasticity with Floquet-Bloch theory \citep{floquet1883equations,bloch1929quantenmechanik} and expands the periodic displacements and material parameters in Fourier series. Truncating these expansions yields a matrix differential system governing the thickness dependence. Both in-plane displacement components are retained without imposing beam kinematics.

The remainder of this paper is organized as follows. Section~\ref{Problem formulation} presents the incremental governing equations and surface boundary conditions, while Section~\ref{Dispersion relation} derives the dispersion relation using Fourier expansion. Section~\ref{Application} specializes the framework to a two-material unit cell and compares its predictions with finite element simulations and beam theories. Section~\ref{Parametric analysis} examines the effects of material, geometric, and pre-stretch parameters on the dispersion curves and band gaps. Section~\ref{Discussion} identifies critical conditions for the emergence of degeneracy points and assesses the effective thickness approximation when the compatibility restrictions for a piecewise homogeneous pre-deformation are relaxed. Finally, Section~\ref{Conclusion} summarizes the main conclusions and outlines directions for future research.

\section{Problem formulation}\label{Problem formulation}
\begin{figure}[htbp]
     	\centering
        \includegraphics[width=0.8\linewidth]{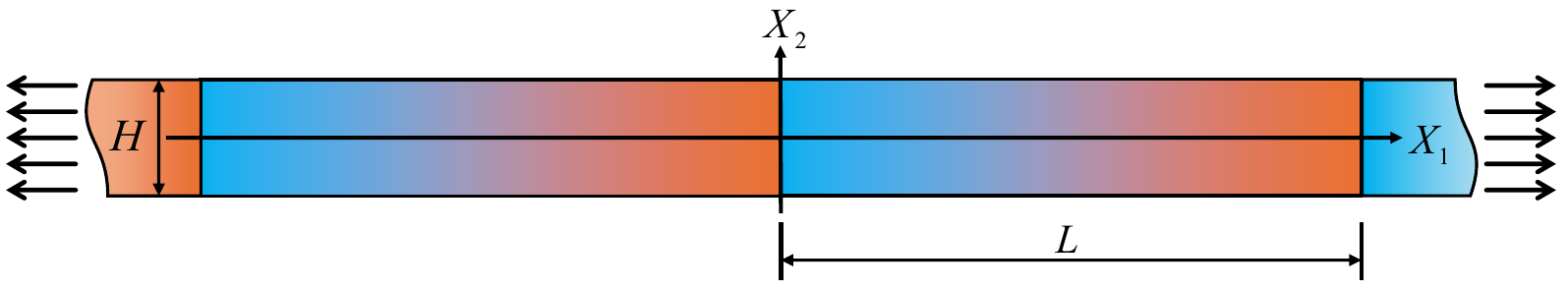}
     	\caption{Geometry of a periodically arrayed hyperelastic material under pre-stretch.}
        \label{fig:model-general}
\end{figure}

We consider a metastructure composed of a periodically arranged hyperelastic material, as illustrated in Figure \ref{fig:model-general}. The structure is characterized by a spatial period of length $L$. We adopt a plane-strain setting and assume that the unit cell of length $L$ is compressible and inhomogeneous. Therefore, both the elastic modulus and the mass density vary along the horizontal (or $X_1$-) direction. The general theory of nonlinear elasticity is employed \citep{ogden1997non}, and the thickness $H$ may be taken as arbitrary. One of our main objectives is to extend the classical plane wave expansion method, commonly applied to stiff materials, to account for finite pre-deformation in soft metastructures.

The metastructure is uniaxially stretched in the $X_1$-direction. We then study small-amplitude waves propagating in the pre-stretched configuration. To explore waves propagating in a pre-stressed medium with small amplitudes, we adopt the incremental theory developed for general hyperelastic materials \citep{ogden1997non}. In doing so, we denote the initial state by $\mathcal{B}_0$ whose geometry is depicted in Figure \ref{fig:model-general}. Applying a uni-axial stretch transforms the unit cell from the reference configuration $\mathcal{B}_0$ to the current configuration $\mathcal{B}_e$, in which the cell length and thickness become $l$ and $h$, respectively. For the present structure, it is convenient to adopt the Cartesian coordinate system in all configurations. As a result, the position vectors for a representative material particle are denoted by $\mathbf{X}\,(X_1,\,X_2)$ and $\mathbf{x}\,(x_1,\,x_2)$ in $ \mathcal{B}_0$ and $ \mathcal{B}_e$, respectively, with the associated orthonormal basis $\{\mathbf{E}_1,\,\mathbf{E}_2\}$ and $\{\mathbf{e}_1,\,\mathbf{e}_2\}$. The shear modulus and mass density of the unit cell at $\mathcal{B}_0$ are denoted $\mu\,(X_1)$ and $\rho_0\,(X_1)$, respectively. Considering the periodicity, we write 
\begin{equation}
    \mu\,(X_1+L)= \mu\,(X_1),\quad \rho_0\,(X_1+L)= \rho_0\,(X_1).
\end{equation}
In the current configuration $\mathcal{B}_e$, the density becomes $\rho\,(x_1)$ and the periodicity leads to $\rho(x_1)=\rho(x_1+l)$. 

We further superimpose an infinitesimal time-dependent displacement $\mathbf{u}$ on $\mathcal{B}_e$ to generate a new configuration $\mathcal{B}_t$ and the new position vector for the same material point becomes $\tilde{\mathbf{x}}$. It then follows that
\begin{equation}
    \tilde{\mathbf{x}}(\mathbf{X},t)=\mathbf{x}(\mathbf{X})+\mathbf{u}(\mathbf{X},t).
    \label{eq:x}
\end{equation}
The deformation gradients arising from $ \mathcal{B}_0 \rightarrow \mathcal{B}_e $ and $ \mathcal{B}_0 \rightarrow \mathcal{B}_t $ are represented by $ \bar{\mathbf{F}} $ and $ \mathbf{F} $, respectively, and are given by
    \begin{equation}
    \bar{\mathbf{F}}=\bar{\lambda}_1(X_1)\mathbf{e}_1\otimes\mathbf{E}_1+\bar{\lambda}_2\mathbf{e}_2\otimes\mathbf{E}_2,\quad \mathbf{F}=\tilde{x}_{i,A}\mathbf{e}_i\otimes\mathbf{E}_A,
    \label{eq:deformation-gradient}
    \end{equation}
where $\bar{\lambda}_i$ $(i=1,2)$ denotes the principal stretch in the $X_i$-direction. We assume constant stretch in the $X_2$-direction, which ensures that the lateral surfaces remain uniformly flat throughout the deformation. This restriction implies that the Poisson's ratio of the unit cell shall vary in a compensating way. Here and throughout, the summation convention is adopted, and a comma denotes differentiation with respect to the implied coordinate. Furthermore, we employ the convention that capital letters refer to coordinates in $\mathcal{B}_0$, while lowercase letters refer to coordinates in $\mathcal{B}_e$. It then follows from equation~\eqref{eq:x} that 
    \begin{equation}
    	F_{iA}=(\delta_{ij}+u_{i,j})\bar{F}_{jA},
    \end{equation}
where $\delta_{ij}$ stands for the Kronecker delta.

In the absence of body forces, the equation of motion in $\mathcal{B}_t$ reads
\begin{equation}
    \operatorname{Div}\mathbf{S}=\rho_0\ddot{\mathbf{u}},
    \label{eq:motion}
\end{equation}
where `$\operatorname{Div}$' denotes the divergence operator with respect to $\mathcal{B}_0$, a superposed dot indicates differentiation with respect to time, and $\mathbf{S}$ stands for the nominal stress tensor. Denoting the strain-energy function by $W$, the nominal stress is given by
\begin{equation}
    \mathbf{S}=\frac{\partial W}{\partial\mathbf{F}},\quad\mbox{or}\quad S_{Ai}=\frac{\partial W}{\partial F_{iA}}.
    \label{eq:nominal}
\end{equation}
Similarly, the equilibrium equation in the pre-stressed state $\mathcal{B}_e$ is written as 
\begin{equation}
    \operatorname{Div}\bar{\mathbf{S}}=\mathbf{0}.
    \label{eq:equilibrium}
\end{equation}
In particular, $\bar{\mathbf{S}}$ is obtained from \eqref{eq:nominal} by replacing $\mathbf{F}$ with $\bar{\mathbf{F}}$ and is therefore also diagonal. The upper and lower surfaces are traction-free, giving rise to
\begin{equation}
    \bar{\mathbf{S}}^{\mathsf T}\mathbf{E}_2=\mathbf{S}^{\mathsf T}\mathbf{E}_2=\mathbf{0},\quad\mbox{at}\quad X_2=\pm\frac{H}{2},
\end{equation}
where the superscript $^\mathsf{T}$ denotes the transpose.

To formulate the incremental equations, we define \citep{fu1999nonlinear}
    \begin{equation}
    \boldsymbol{\chi}^{\mathsf T}=\bar{J}^{-1}\bar{\mathbf{F}}(\mathbf{S}-\bar{\mathbf{S}}),
    \end{equation}
where $\bar{J} =\det\bar{\mathbf{F}}$. By virtue of the identity $\operatorname{div}(\bar{J}^{-1}\bar{\mathbf{F}}) =\mathbf{0}$ and equations \eqref{eq:motion}, \eqref{eq:equilibrium}, we arrive at
\begin{equation}
\operatorname{div}\boldsymbol{\chi}^{\mathsf T} = \rho \ddot{\mathbf{u}}.
\label{eq:incremental-eq}
\end{equation}
For waves of small amplitude, i.e., $|\mathbf{u}| \ll 1$, the incremental stress $\boldsymbol{\chi}$ can be expanded in terms of $\mathbf{u}$. Retaining only the linear terms yields
\begin{equation}
\chi_{ij} = \mathcal{A}_{jilk} u_{k,l}.
\end{equation}
In the above expression, the first-order instantaneous moduli $\mathcal{A}_{jilk}(x_1)$, which are functions of $x_1$, are given by \citep{ogden1997non,fu1999nonlinear}
\begin{equation}
 	\mathcal{A}_{jilk}(x_1)={\bar{J}}^{-1}{\bar{F}}_{jA}{\bar{F}}_{lB}\frac{\partial^2W}{\partial F_{iA}\partial F_{kB}}\Bigg|_{{\mathbf{F}}=\bar{\mathbf{F}}},
    \label{eq:moduli}
 	\end{equation}
where $W$ is the strain-energy function. For isotropic hyperelastic materials considered here, $W$ is assumed to depend on the principal stretches $\bar{\lambda}_i$ ($i=1,2$). In this way, the non-vanishing components of the first-order instantaneous modulus tensor read \citep{ogden1997non}
 	\begin{equation}
 	\begin{aligned}
    &\mathcal{A}_{iijj}=\bar{J}^{-1}\bar{\lambda}_1\bar{\lambda}_2W_{ij},\\&\mathcal{A}_{ijkl}=\frac{\bar{\lambda}_i^2}{\bar{J}^(\bar{\lambda}_i^2-\bar{\lambda}_j^2)}(\bar{\lambda}_i W_{i}-\bar{\lambda}_j W_{j})\delta_{ik}\delta_{jl}+\frac{\bar{\lambda}_i\bar{\lambda}_j}{\bar{J}^(\bar{\lambda}_i^2-\bar{\lambda}_j^2)}(\bar{\lambda}_j W_{i}-\bar{\lambda}_i W_{j})\delta_{il}\delta_{jk},\ i\neq j,
    \label{eq:1st-A}
 	\end{aligned}
 	\end{equation}
 where no summation is implied over repeated indices and for simplicity $ W_i=\partial W/\partial \bar{\lambda}_i,W_{ij}=\partial ^2 W/\partial\bar{\lambda}_i \partial\bar{\lambda}_j $.

In component form, equation \eqref{eq:incremental-eq} can be rewritten as
\begin{equation}
\chi_{ij,j}=(\mathcal{A}_{jilk} u_{k,l})_{,j}=\rho\ddot{u}_{i}.
\label{eq:G.E.}
\end{equation}
By imposing periodicity, the material parameters satisfy $\mathcal{A}_{jilk}(x_1)=\mathcal{A}_{jilk}(x_1+l)$, $\rho(x_1)=\rho(x_1+l)$, where $l$ is the updated period of the structure in $\mathcal{B}_e$.

Expanding $ \chi_{ij,j} $ in component form yields
 	\begin{equation}
    \chi_{ij,j}=\chi_{i1,1}+\chi_{i2,2}=\left(\mathcal{A}_{1i1k}(x_1) u_{k,1}+\mathcal{A}_{1i2k}(x_1) u_{k,2}\right)_{,1}+\left(\mathcal{A}_{2i1k}(x_1) u_{k,12}+\mathcal{A}_{2i2k}(x_1) u_{k,22}\right).
        \label{eq:compnts of chi}
 	\end{equation}
The components of the traction vector $ \mathbf{t} $, with normal pointing in the positive $ x_2 $-direction, take the following form:
	\begin{equation}
	t_i=\chi_{i2}=\mathcal{A}_{2ilk} u_{k,l},\quad i=1,2.
	\end{equation}
Thus, the associated boundary conditions are given by
	\begin{equation}
	\mathcal{A}_{21lk} u_{k,l}=\mathcal{A}_{22lk}u_{k,l}=0,\quad{\rm {at}}\ x_2=\pm \frac{h}{2}.
    \label{eq:BC}
	\end{equation}
    
To facilitate the subsequent analysis, we introduce the matrices $ \mathbf{Q} $, $ \mathbf{R} $, and $ \mathbf{T} $ by expressing the elastic moduli appearing in equation~\eqref{eq:compnts of chi} in matrix form. Their components are defined as
 	\begin{equation}
 		Q_{ik}(x_1)=\mathcal{A}_{1i1k}(x_1),\quad R_{ik}(x_1)=\mathcal{A}_{1i2k}(x_1),\quad T_{ik}(x_1)=\mathcal{A}_{2i2k}(x_1).
 	\end{equation}
    
With these definitions, equations~\eqref{eq:G.E.} and~\eqref{eq:BC} can be rewritten in matrix form as
 	\begin{equation}
 	\left(\mathbf{Q}(x_1)\mathbf{u}_{,1}+\mathbf{R}(x_1)\mathbf{u}_{,2}\right)_{,1}+\left(\mathbf{R}^{\mathsf T}(x_1)\mathbf{u}_{,12}+\mathbf{T}(x_1)\mathbf{u}_{,22}\right)=\rho(x_1)\ddot{\mathbf{u}},
    \label{eq:G.E.-QRT}
 	\end{equation}
 	and
 	\begin{equation}
 	\mathbf{t}=\mathbf{R}^{\mathsf T}(x_1)\mathbf{u}_{,1}+\mathbf{T}(x_1)\mathbf{u}_{,2}=\mathbf{0},\quad {\rm {at}}\ x_2=\pm \frac{h}{2}.
    \label{eq:BC-QRT}
 	\end{equation}

We have now formulated the incremental equations and boundary conditions for the unit cell. Next, Floquet-Bloch theory and Fourier expansion will be used to address the eigenvalue problem associated with \eqref{eq:G.E.-QRT}.

\section{Dispersion relation}\label{Dispersion relation}

Since the instantaneous moduli $ \mathcal{A}_{jilk}(x_1) $ and the mass density $ \rho(x_1)$ are periodic with period $l$, they can be expanded in Fourier series as
 	\begin{equation}
 		\mathcal{A}_{jilk}(x_1)=\sum_{n=-\infty}^\infty\mathcal{A}_{jilk}^n{\rm e}^{{\rm i}{g}_{n}{x}_1},\quad \rho(x_1)=\sum_{n=-\infty}^\infty\rho_n{\rm e}^{{\rm i}{g}_{n}{x}_1},
 	\end{equation}
where $ {g}_{n}=2{n}\pi/l$ and $\rm i=\sqrt{-1}$. The coefficients $ \mathcal{A}_{jilk}^n $ and $ \rho_n$ are given by
 	\begin{equation}
 	\mathcal{A}_{jilk}^n=\frac{1}{l}\int_0^l\mathcal{A}_{jilk}(x_1) {\rm e}^{-{\rm i}{g}_{n}{x}_1}\mathrm{d}x_1,\quad
 	\rho_n=\frac{1}{l}\int_0^l\rho(x_1) {\rm e}^{-{\rm i}{g}_{n}{x}_1}\mathrm{d}x_1.
     \label{eq:fourier-A}
 	\end{equation}
Correspondingly, we write
 	\begin{equation}
 		\{\mathbf{Q}(x_1),\mathbf{R}(x_1),\mathbf{T}(x_1)\}=\sum_{n=-\infty}^\infty\{\mathbf{Q}_n,\mathbf{R}_n,\mathbf{T}_n \}\ {\rm e}^{{\rm i}{g}_{n}{x}_1},
 	\end{equation}

According to Floquet-Bloch theory, equation \eqref{eq:G.E.-QRT} admits a Bloch solution of the form
 	\begin{equation}
 	\mathbf{u}={\rm e}^{{\rm i}(k{x}_1-\omega{t})}\sum_{n=-\infty}^\infty{\mathbf{ z}}_n(x_2){\rm e}^{{\rm i}{g}_{n}{x}_1}=\sum_{{n}=-\infty}^\infty{\mathbf{ z}}_{n}({x}_2){\rm e}^{{\rm i}({k}_{n}{x}_1-\omega{t})},
    \label{eq:u-Floquet}
 	\end{equation}
where $k$ signifies the wavenumber, $k_n=k+g_n$, $ \omega $ is the angular frequency and $ {\mathbf{ z}}_n(x_2) $ are unknown functions. By virtue of \eqref{eq:u-Floquet}, we proceed by expressing each term in \eqref{eq:G.E.-QRT} as a Cauchy product:
 	\begin{equation}
 	\begin{aligned}
 	&\left(\mathbf{Q}(x_1)\mathbf{u}_{,1}\right)_{,1}=\sum_{n=-\infty}^\infty\sum _{m=-\infty }^{\infty }\left(-k_n k_m \mathbf{Q}_{n-m}{\mathbf{ z}}_m(x_2)\right){\rm e}^{{\rm i} ( k_n x_1- \omega t)},\\&\left(\mathbf{R}(x_1)\mathbf{u}_{,2}\right)_{,1}=\sum_{n=-\infty}^\infty\sum _{m=-\infty }^{\infty }\left({\rm i} k_n \mathbf{R}_{n-m} \mathbf{ z}_{m}'(x_2)\right){\rm e}^{{\rm i} ( k_n x_1- \omega t)},\\&\left(\mathbf{R}^{\mathsf T}(x_1)\mathbf{u}_{,1}\right)_{,2}=\sum_{n=-\infty}^\infty\sum _{m=-\infty }^{\infty }\left({\rm i} k_m \mathbf{R}^{\mathsf T}_{n-m}\mathbf{ z}_{m}'(x_2)\right){\rm e}^{{\rm i}( k_n x_1- \omega t)},\\&\left(\mathbf{T}(x_1)\mathbf{u}_{,2}\right)_{,2}=\sum_{n=-\infty}^\infty\sum _{m=-\infty }^{\infty }\left(\mathbf{T}_{n-m} \mathbf{ z}_{m}''(x_2)\right){\rm e}^{{\rm i}( k_n x_1- \omega t)},\\&\rho(x_1)\ddot{\mathbf{ u}}=\sum_{n=-\infty}^\infty \sum _{m=-\infty }^{\infty }\left(-\omega^2 \rho_{n-m} \mathbf{ z}_{m}(x_2)\right){\rm e}^{{\rm i} \left( k_n x_1- \omega t\right)}.
    \label{eq:G.E.-series}
 	\end{aligned}
 	\end{equation}
 	
By equating the coefficients of ${\rm e}^{{\rm i}(k_nx_1-\omega t)}$ in equation~\eqref{eq:G.E.-QRT}, we obtain an infinite system of coupled ordinary differential equations. The system is truncated by retaining $2N+1$ Fourier modes, with $m,n\in\{-N,\ldots,0,\ldots,N\}$, yielding
 	\begin{equation}
 	\sum_{{m}=-N}^N\left(\mathbf{T}_{n-m} \mathbf{ z}_{m}''(x_2)+{\rm i}\left(k_n\mathbf{R}_{n-m}+k_m\mathbf{R}^{\mathsf T}_{n-m}\right)\mathbf{ z}_{m}'(x_2)-k_n k_m \mathbf{Q}_{n-m}\mathbf{ z}_{m}(x_2)+\omega^2 \rho_{n-m}\mathbf{ z}_{m}(x_2)\right)=\mathbf{0}.
    \label{eq:G.E.-2N+1}
 	\end{equation}
Introducing the block matrices \citep{shuvalov2024stroh}
\begin{equation}
    \widetilde{\mathbf{T}}_{nm}=\mathbf{T}_{n-m},\quad \widetilde{\mathbf{R}}_{nm}=k_n\mathbf{R}_{n-m},\quad \widetilde{\mathbf{Q}}_{nm}=k_nk_m\mathbf{Q}_{n-m},\quad \widetilde{\boldsymbol{\rho}}_{nm}=\rho_{n-m}\mathbf{I},
    \label{eq:matrices}
\end{equation}
and defining the vector of Fourier amplitudes as
\begin{equation}
\mathbf Z=
(\mathbf z_{-N},\ldots,\mathbf z_0,\ldots,\mathbf z_N)^{\mathsf T},
\end{equation}
the truncated system \eqref{eq:G.E.-2N+1} can be written as
\begin{equation}
    \widetilde{\mathbf{T}}\mathbf{Z}''(x_2)+{\rm i}\left(\widetilde{\mathbf{R}}+\widetilde{\mathbf{R}}^{\mathsf H}\right)\mathbf{Z}'(x_2)-\left(\widetilde{\mathbf{Q}}-\omega^2 \widetilde{\boldsymbol{\rho}}\right)\mathbf{Z}(x_2)=\mathbf{0},
\end{equation}
where the superscript $^{\mathsf H}$ denotes Hermitian transpose.

We look for a trial solution of \eqref{eq:G.E.-2N+1} in the form
\begin{equation}
    \mathbf{z}_{m}(x_2)=\mathbf{a}_{m}{\rm e}^{{\rm i} p x_2},
    \label{eq:trial-sol}
\end{equation}
where $p$ is a constant and $\mathbf{a}_{m}$ is a constant vector. Substituting the trial solution~\eqref{eq:trial-sol} into 
equation~\eqref{eq:G.E.-2N+1}, we have
	\begin{equation}
 	\sum_{{m}=-N}^N \left(p^2\mathbf{T}_{n-m}+p(k_n\mathbf{R}_{n-m}+k_m\mathbf{R}^{\mathsf T}_{n-m})+k_n k_m\mathbf{Q}_{n-m}-\omega^2 \rho_{n-m}\right)\mathbf{a}_m=\mathbf{0}.
    \label{eq:eigen-p}
 	\end{equation}

Using the block matrices defined in \eqref{eq:matrices} and defining
\begin{equation}
    \mathbf{A}
    =
    \left(
    \mathbf{a}_{-N},\ldots,\mathbf{a}_{0},
    \ldots,\mathbf{a}_{N}
    \right)^{\mathsf T},
\end{equation}
equation~\eqref{eq:eigen-p} can be expressed in the compact matrix form
\begin{equation}
\left(
p^2\widetilde{\mathbf{T}}
+p\left(\widetilde{\mathbf{R}}
+\widetilde{\mathbf{R}}^{\mathsf H}\right)
+\widetilde{\mathbf{Q}}
-\omega^2\widetilde{\boldsymbol{\rho}}
\right)
\mathbf{A}=\mathbf{0}.
\label{eq:quadratic-eigen}
\end{equation}
Note that the dimension of the coefficient matrix is $2(2N+1)\times2(2N+1)$. To identify a non-trivial solution of $\mathbf{A}$, we require
\begin{equation}
    \det\left(
p^2\widetilde{\mathbf{T}}
+p\left(\widetilde{\mathbf{R}}
+\widetilde{\mathbf{R}}^{\mathsf H}\right)
+\widetilde{\mathbf{Q}}
-\omega^2\widetilde{\boldsymbol{\rho}}
\right)=0,
\end{equation}
which will determine $4(2N+1)$ eigenvalues of $p$. Denoting the $j$th eigenvalue and the associated eigenvector by $p_j$ and $\mathbf{a}_n^j$, the general solution of $\mathbf{u}$ is given by
 	\begin{equation}
 	\mathbf{u}=\sum_{{n}=-N}^N \left( \sum_{j=1}^{4(2N+1)} C_j \mathbf{a}_{n}^{j} {\rm e}^{{\rm i}{p}_j x_2} \right){\rm e}^{{\rm i}({k}_{n}{x}_1-\omega{t})},
    \label{eq:sol-general}
 	\end{equation}
 where $ C_j$ $(j=1,2,\dots,4(2N+1))$ are arbitrary constants.

Substituting the general solution \eqref{eq:sol-general} into \eqref{eq:BC-QRT} gives rise to
 	\begin{equation}
 	\mathbf{t}=\sum_{{n}=-N}^N \left(\sum_{{m}=-N}^N \sum_{{j}=1}^{4(2N+1)}{\rm i}\left(\mathbf{R}^{\mathsf T}_{n-m}k_m \mathbf{a}_{m}^{j}+ \mathbf{T}_{n-m}p_j \mathbf{a}_{m}^{j}\right)C_j {\rm e}^{{\rm i}{p}_{j}{x}_2} \right){\rm e}^{{\rm i}({k}_{n}{x}_1-\omega{t})}=\mathbf{0},\quad{\rm {at}}\ x_2=\pm \frac{h}{2}.
    \label{eq:t-series}
 	\end{equation}
We then extract the coefficient matrix of $\mathbf{C}=(C_1,\ldots,C_{4(2N+1)})^{\mathsf T}$ and obtain
 	\begin{equation}
 	\mathbf{G} \mathbf{C} =\mathbf{0},
 	\end{equation}
where $\mathbf{G}$ is a $4(2N+1)\times4(2N+1)$ matrix whose lengthy expression is not written out for brevity. In order to admit a non-trivial solution, $ \mathbf{G} $ must be singular, leading to an algebraic equation
 	\begin{equation}
 	\det\mathbf{G}=0.
    \label{eq:dispsMat-ReDet}
 	\end{equation}
By solving the above equation in $k\in[0,2\pi/l]$ (note that the irreducible Brillouin zone is actually $k\in[0,\pi/l]$), we are able to determine the dispersive relation between the angular frequency $\omega$ and the wavenumber $k$ when other parameters are prescribed. 

\section{Application to a two-material unit cell}\label{Application}
In the previous section, a general theoretical model is established to determine the dispersion relation of a metastructure with periodically varying material properties. We now consider a special case where the unit cell consists of two homogeneous materials. The stability and wave propagation characteristics of similar periodic structures have been investigated by \citet{bigoni2002statics,galich2017elastic,fu2027wave}.

We focus for the moment on the compressible neo-Hookean material whose strain-energy function (under plane-strain) takes the following form \citep{pence2015compressible}:
 	\begin{equation}
 	W=\frac{\mu}{2}(\operatorname{tr}\mathbf{B}-2-2\log\sqrt{\det{\mathbf{B}}})+\frac{\mu\nu}{1-2\nu}(\sqrt{\det{\mathbf{B}}}-1)^2,
    \label{eq:neo-Hookean}
 	\end{equation}
where $\mu$ and $\nu$ respectively represent the shear modulus and Poisson's ratio, and $ \mathbf{B}=\mathbf{F}\mathbf{F}^{\mathsf T} $.

\begin{figure}[htbp]
     	\centering
        \includegraphics[width=0.8\linewidth]{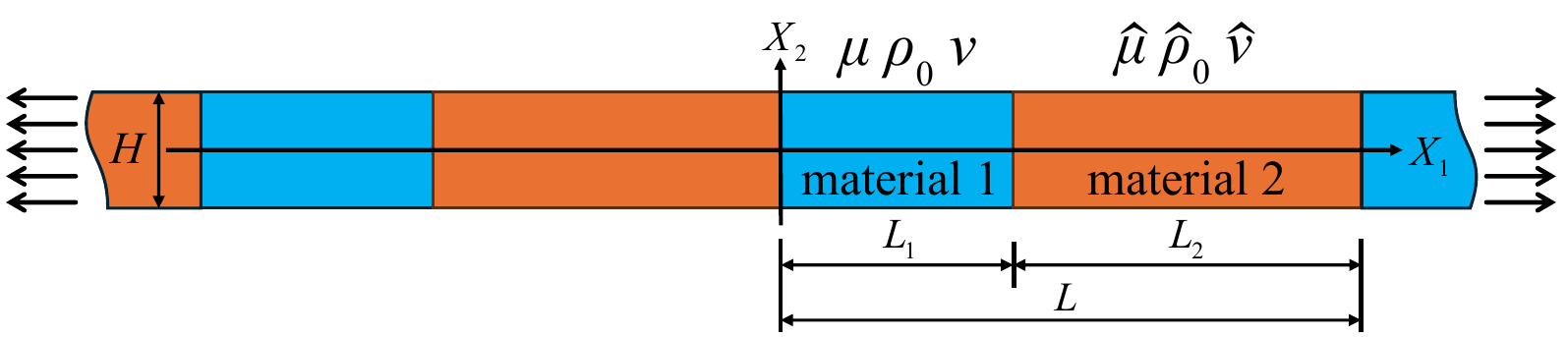}
     	\caption{Geometry of a periodically arrayed two-material system under pre-stretch.}
        \label{fig:model}
\end{figure}

Figure~\ref{fig:model} shows the geometry of the metastructure. The unit cell is composed of two homogeneous materials with lengths $L_1$ and $L_2$ in the reference configuration ($L=L_1+L_2$), corresponding to the blue (material $1$) and red (material $2$) regions, respectively. To distinguish physical quantities associated with the two materials, we adopt the convention that a hatted quantity pertains to material $2$. Quantities that are identical in both materials are written without a hat. In this way, we write 
\begin{equation}
    \mu(X_1),~~\rho_0(X_1),~~\nu(X_1)=
    \begin{cases}
    \mu,~~\rho_0,~~\nu,&0\leq X_1\leq L_1, \\
    \hat{\mu},~~\hat{\rho}_0,~~\hat{\nu},& L_1\leq X_1\leq L.
    \end{cases}\label{eq:piecewise}
\end{equation}

We consider the pre-stretched configuration $\mathcal{B}_e$ to be piecewise homogeneous within the unit cell. Accordingly, the principal stretches are given by
\begin{equation}
\bar{\lambda}_1(X_1)=
\begin{cases}
\lambda_1, & 0\leq X_1\leq L_1, \\
\hat{\lambda}_1, & L_1\leq X_1\leq L,
\end{cases}
\qquad
\bar{\lambda}_2=\lambda_2,\quad 0\leq X_1\leq L.
\label{eq:stretches}
\end{equation}
The corresponding geometrical dimensions in $\mathcal{B}_e$ are
\begin{equation}
 	l_1=\lambda_1 L_1,\quad l_2=\hat{\lambda}_1 L_2,\quad h=\lambda_2 H.
    \label{eq:deformed-geometry}
 	\end{equation}
Consequently, the length of the deformed unit cell is
\begin{equation}
    l=\lambda_1 L_1+\hat{\lambda}_1 L_2=\Lambda_1L,
    \label{eq:continuity-length}
\end{equation}
where we define $\Lambda_1$ as the macroscopic stretch of the unit cell.

We mention that $\eqref{eq:stretches}_2$ ensures continuity of the vertical displacement and implies that the lateral surfaces remain flat after the uni-axial stretch. Furthermore, the traction-free conditions at the upper and lower surfaces and that the interface between the two materials
is perfectly bonded in $\mathcal{B}_e$ yield
\begin{equation}
    S_{22}=0,\quad\hat{S}_{22}=0,\quad
    S_{11}=\hat{S}_{11}.
    \label{eq:interface}
\end{equation}

In fact, equations \eqref{eq:continuity-length}, and $\eqref{eq:interface}$ constitute a system of four equations that determine $\lambda_1$, $\hat{\lambda}_1$, $\lambda_2$, and $\hat{\nu}$ once $\mu$, $\hat{\mu}$, $\nu$, and $\Lambda_1$ are specified. Conversely, if $\hat{\nu}$ is specified, the shear modulus $\hat{\mu}$ can be determined instead. This indicates that the material parameters of the two constituent materials cannot be chosen independently if continuity across the interface is to be maintained. In Section~\ref{Discussion}, we further examine the applicability of the present theoretical framework if this continuity constraint is relaxed. When the strain-energy function \eqref{eq:neo-Hookean} is employed, equation $\eqref{eq:interface}_1$ (or $\eqref{eq:interface}_2$) determines the relation between $\lambda_2$ and $\lambda_1$ (or $\hat{\lambda}_1$). We then obtain the following two equations from $\eqref{eq:interface}$:
\begin{equation}
\begin{aligned}
  &\frac{\sqrt{-3 \lambda _1^2 \nu ^2+2 \lambda _1^2 \nu +4 \nu ^2-4 \nu +1}+\lambda _1 \nu }{2 \lambda _1^2 \nu -2 \nu +1}=\frac{\sqrt{-3 \hat{\lambda} _1^2 \hat{\nu} ^2+2 \hat{\lambda} _1^2 \hat{\nu} +4 \hat{\nu} ^2-4 \hat{\nu} +1}+\hat{\lambda} _1 \hat{\nu}\ }{2\hat{\lambda} _1^2 \hat{\nu} -2 \hat{\nu} +1},\\&
  \mu \frac{ (\lambda _1^2 (-2 \lambda _2^2 \nu +2 \nu -1)+2(\lambda _1 \lambda _2-1) \nu +1)}{\lambda _1 (2 \nu -1)}=\hat{\mu} \frac{ (\hat{\lambda} _1^2 (-2 \hat{\lambda} _2^2 \hat{\nu} +2 \hat{\nu} -1)+2 (\hat{\lambda} _1 \hat{\lambda} _2-1) \hat{\nu} +1)}{\hat{\lambda} _1 (2 \hat{\nu} -1)}.
    \label{eq:continuity-interface}  
\end{aligned}
\end{equation}

Next, we introduce four dimensionless ratios, $\alpha$, $\beta$, $\gamma$, and $\zeta$, which represent the initial length ratio, aspect ratio (thickness-to-length ratio), density ratio, and modulus ratio, respectively. They are defined as
\begin{equation}
 	\alpha=\frac{L_2}{L},\quad \beta=\frac{H}{L},\quad \gamma=\frac{\hat{\rho}_0}{\rho_0},\quad \zeta=\frac{\hat{\mu}}{\mu}.
    \label{eq:ratio-parameters}
\end{equation}
Furthermore, we nondimensionalize all quantities with dimensions of length by $L$, and all quantities with dimensions of stress by $\mu$. We also introduce the dimensionless frequency and wavenumber as
\begin{equation}
        \omega^*=\frac{\omega}{(\sqrt{\mu/\rho_0}/L)},\quad k^*=\frac{kl}{2\pi}.
\end{equation}
For convenience, the superscript $^*$ will be omitted hereafter and the same symbols will be used to denote the corresponding dimensionless quantities throughout the subsequent analysis.

\begin{figure}[ht]
    \centering
    {\begin{overpic}[width=0.49\linewidth]{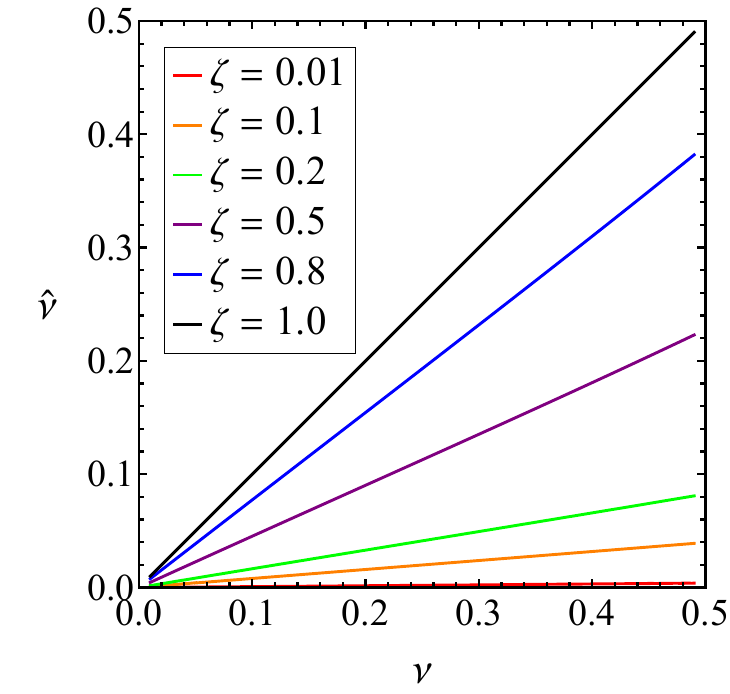}\put(1,91){\large\textbf{(a)}}
        \end{overpic}}
    \hfill
    {\begin{overpic}[width=0.49\linewidth]{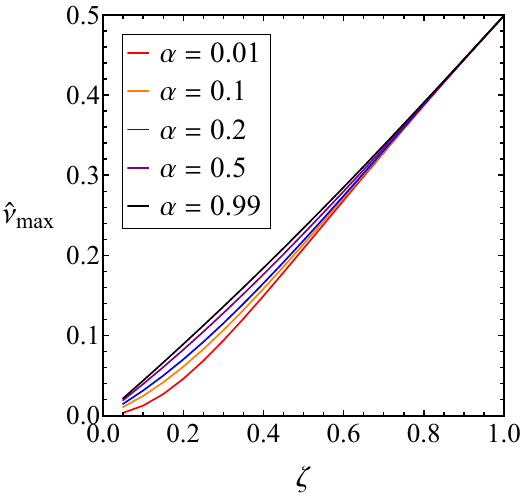}\put(1,91){\large\textbf{(b)}}
        \end{overpic}}
        
    \caption{Dependence of (a) $\hat{\nu}$ on $\nu$ for various values of $\zeta$ with $\alpha=0.5$, and (b) $\hat{\nu}_{\rm max}$ on $\zeta$ for various values of $\alpha$ with $\nu=0.499$. The pre-stretch is prescribed by $\Lambda_1=1.1$ in both cases.}
    \label{fig:parameter}
\end{figure}

It is worth noting that equations \eqref{eq:continuity-length} and \eqref{eq:continuity-interface} are independent of the parameters $\beta$ and $\gamma$. Therefore, setting $\alpha=0.5$ and $\Lambda_1=1.1$, we plot in Figure \ref{fig:parameter}(a) the variation of $\hat{\nu}$ with $\nu$ for different values of $\zeta$. It can be observed that all curves are nearly straight increasing lines. In particular, when $\zeta=0.01$, corresponding to the case in which material $1$ is much stiffer than material $2$, $\hat{\nu}$ remains very close to zero. For instance, when $\nu=0.499$, we obtain $\lambda_1\approx1.0009$, $\hat{\lambda}_1\approx1.19908$, and $\hat{\nu}\approx0.0038$. These results indicate that the stiffer component undergoes negligible deformation, whereas the deformation is concentrated primarily in the softer component. In this limiting case, the composite system may be regarded as a spring-rigid body system, with the softer material acting as the deformable spring and the stiffer material behaving essentially as a rigid body \citep{bigoni2002statics,brun2010dynamics}.

In particular, $\hat{\nu}$ attains its maximum value, denoted by $\hat{\nu}_{\rm max}$, at $\nu=0.5$. We therefore plot $\hat{\nu}_{\rm max}$ as a function of $\zeta$ in Figure \ref{fig:parameter}(b), where $\nu=0.499$ is adopted as a close approximation to the limiting incompressible case, for several values of $\alpha$. It is observed that $\hat{\nu}_{\rm max}$ is a monotonically increasing function of $\zeta$. As $\zeta\to0$, $\hat{\nu}_{\rm max}\to0$, whereas $\hat{\nu}_{\rm max}=0.499=\nu$ when $\zeta=1$, regardless of the value of $\alpha$. Moreover, the five curves almost coincide, indicating that $\hat{\nu}_{\rm max}$ is only weakly dependent on $\alpha$, which characterizes the volume fraction (or proportion) of material $2$. Overall, Figure \ref{fig:parameter} provides a clear picture of how the Poisson's ratios of the two materials should be selected in order to maintain piecewise homogeneous deformation in $\mathcal{B}_e$ while ensuring continuity across the interface.

Next, we derive the dispersion relation. From equation~\eqref{eq:fourier-A}, the Fourier coefficients of the instantaneous moduli tensor and the density are obtained as
	\begin{equation}
 	\begin{aligned}
 	\mathcal{A}_{jilk}^n&=\frac{1}{l}\left(\int_{0}^{l_1}\mathcal{A}_{jilk}\ {\rm e}^{-{\rm i}{g}_{n}{x}_1}\mathrm{d}x_1+\int_{l_1}^{l}\hat{\mathcal{A}}_{jilk}\ {\rm e}^{-{\rm i}{g}_{n}{x}_1}\mathrm{d}x_1\right)=
 	\left\{
 	\begin{array}{ll}
 	\displaystyle \frac{\mathcal{A}_{jilk}l_1+\hat{\mathcal{A}}_{jilk}l_2}{l_1+l_2}, & n=0, \\ \displaystyle \frac{{\rm i}({\rm e}^{-{\rm i}{g}_{n}{l}_1}-1)}{2n\pi}(\mathcal{A}_{jilk}-\hat{\mathcal{A}}_{jilk}), & n\neq 0,
 	\end{array}
 	\right.\\
 	\rho_n&=\frac{1}{l}\left(\int_{0}^{l_1}\rho\ {\rm e}^{-{\rm i}{g}_{n}{x}_1}\mathrm{d}x_1+\int_{l_1}^{l}\hat{\rho}\ {\rm e}^{-{\rm i}{g}_{n}{x}_1}\mathrm{d}x_1\right)=
 	\left\{
 	\begin{array}{ll}
 	\displaystyle \frac{\rho l_1+\hat{\rho} l_2}{l_1+l_2}, & n=0, \\ \displaystyle \frac{{\rm i}({\rm e}^{-{\rm i}{g}_{n}{l}_1}-1)}{2n\pi}(\rho-\hat{\rho}), & n\neq 0.
 	\end{array}
 	\right.
 	\end{aligned}
 	\end{equation}
Using these expressions and following the general procedure outlined in Section~\ref{Dispersion relation}, we obtain the dispersion relation in the form of equation~\eqref{eq:dispsMat-ReDet}. Throughout this paper, all symbolic calculations are performed using \textit{Mathematica} \citep{wolfram2020mathematicaold}.

Since the truncation parameter $N$ governs the accuracy of the approximation, it is necessary to examine the convergence and performance of the resulting dispersion relation as $N$ increases. Accordingly, in the subsequent analysis, we first validate the proposed theoretical approach and then determine an appropriate value of $N$ that provides a satisfactory balance between computational cost and accuracy. To this end, we also perform a finite element analysis (FEA) using COMSOL and employ the corresponding FEA results as a benchmark for comparison. Furthermore, we note that the same metastructure can be obtained by interchanging the positions of materials $1$ and $2$. This operation is equivalent to replacing $\alpha$, $\gamma$, $\zeta$, and $\nu$ with $1-\alpha$, $1/\gamma$, $1/\zeta$, and $\hat{\nu}$, respectively.

\subsection{Comparison with FEA}\label{Comparison}

In this subsection, we compare the theoretical predictions with finite element results obtained using COMSOL Multiphysics to select an appropriate value of $N$. The simulations are performed in two dimensions using the Solid Mechanics (Elastic Waves) interface under the plane-strain approximation. The Eigenfrequency, Prestressed study is used to compute the eigenfrequencies about the prestressed configuration. Periodic boundary conditions are imposed using COMSOL's built-in periodicity feature. The prestretch is imposed by prescribing only the longitudinal displacement along the lateral edges of the unit cell. At one corner node, only the longitudinal displacement is constrained. The spatial discretization uses quadratic Lagrange elements. A mesh convergence study shows that the relative difference between the results obtained with the finest meshes is less than 0.1\%.

\begin{figure}[htbp]
    \centering
    {\begin{overpic}[width=0.49\linewidth]{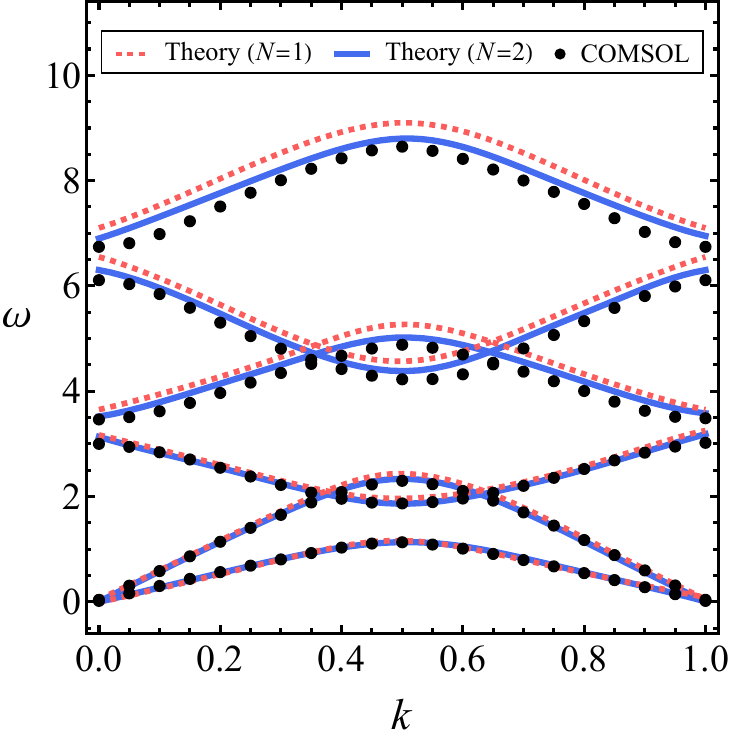}\put(0,100){\large\textbf{(a)}}
        \end{overpic}}
    \hfill
    {\begin{overpic}[width=0.49\linewidth]{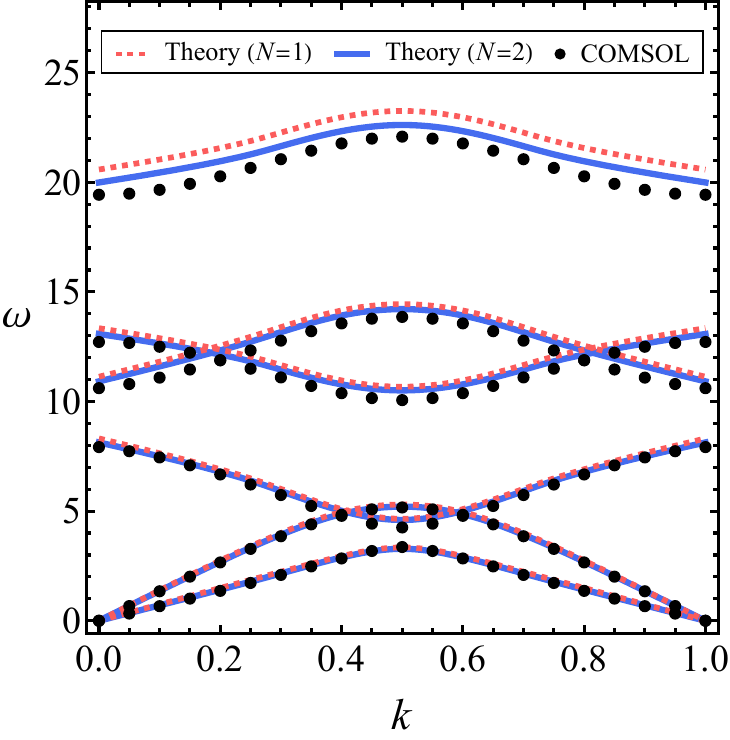}\put(0,100){\large\textbf{(b)}}
        \end{overpic}}
        
    \vspace{5.0ex} 
    {\begin{overpic}[width=0.49\linewidth]{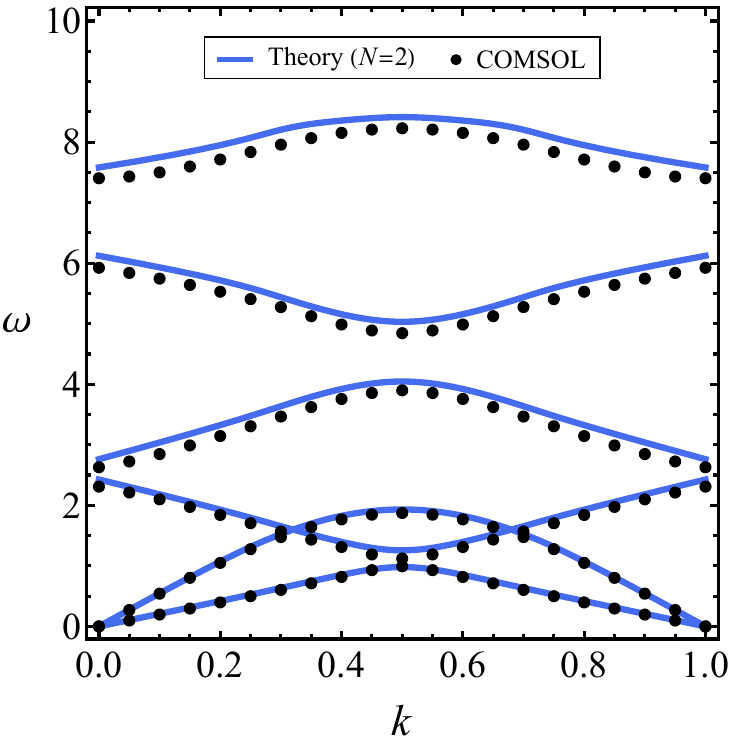}\put(0,100){\large\textbf{(c)}}
        \end{overpic}}
    \hfill
    {\begin{overpic}[width=0.5\linewidth]{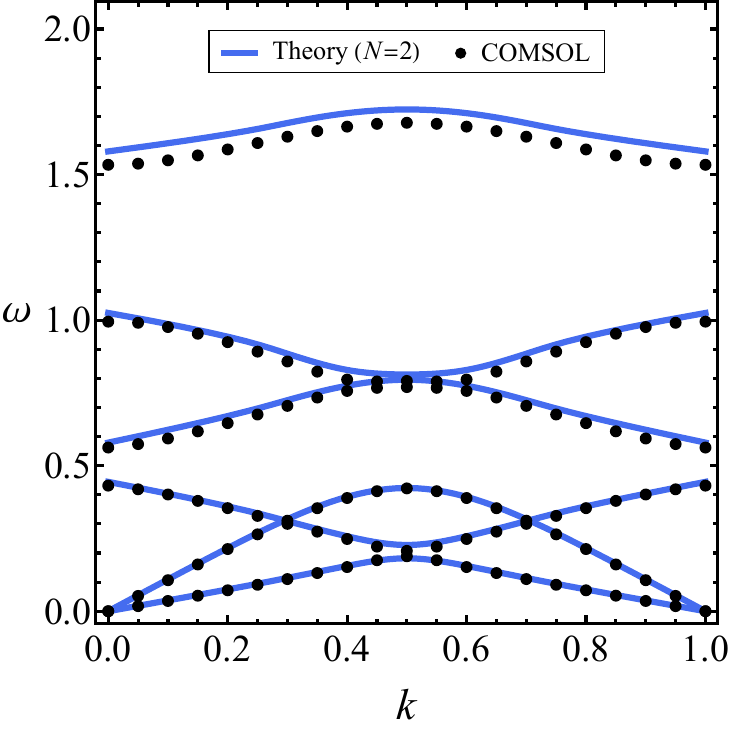}\put(0,100){\large\textbf{(d)}}
\end{overpic}}
\caption{Comparison of the dispersion relations ($\omega$ versus $k$) obtained from the theoretical model with $N=1$ and $N=2$ and from the finite element simulations. The parameters are set to (a) $\alpha=0.4$, $\beta=0.2$, $\gamma=5$, $\zeta=1.2$, $\nu=0.35$, and $\Lambda _{1}=1.2$; (b) $\alpha=0.7$, $\beta=0.3$, $\gamma=0.5$, $\zeta=50$, $\nu=0.004$, and $\Lambda _{1}=1.2$; (c) $\alpha=0.1$, $\beta=0.1$, $\gamma=0.1$, $\zeta=0.1$, $\nu=0.45$, and $\Lambda _{1}=1.1$; (d) $\alpha=0.5$, $\beta=0.15$, $\gamma=1$, $\zeta=0.01$, $\nu=0.3$, and $\Lambda _{1}=1.1$.}\label{fig:N1N2}
\end{figure}

To this end, we select four representative sets of parameters and present the corresponding dispersion curves in Figure~\ref{fig:N1N2}. The results for both $N=1$ and $N=2$ are shown in Figures~\ref{fig:N1N2}(a) and \ref{fig:N1N2}(b), whereas only the results for $N=2$ are presented in Figures~\ref{fig:N1N2}(c) and \ref{fig:N1N2}(d). In all panels, the red dashed lines, blue solid lines, and black dots denote the theoretical predictions for $N=1$, the theoretical predictions for $N=2$, and the finite element simulation results, respectively. The parameters associated with each panel are listed in Table~\ref{tab:parameter}. We emphasize that each row contains a total of $9$ parameters. The first $6$ parameters are prescribed, while the remaining $3$ parameters are determined by solving equations~\eqref{eq:continuity-length} and \eqref{eq:continuity-interface}. For Figure \ref{fig:N1N2}(b), we choose $\nu=0.004$ to obtain an admissible value of $\hat{\nu}$ at $\zeta=50$.

\begin{table}[ht]
    \centering
    \begin{tabular}{|c|c|c|c|c|c|c|c|c|c|}
        \hline \rule{0pt}{20pt} Panel& $\alpha=\dfrac{L_2}{L}$ & $\beta=\dfrac{H}{L}$ & $\gamma=\dfrac{\hat{\rho}_0}{\rho_0}$ & $\zeta=\dfrac{\hat{\mu}}{\mu}$ & $\nu$ & $\Lambda_1$ & $\hat{\nu}$ & $\lambda_1$ & $\hat{\lambda}_1$ \\ [10pt]\hline Figure \ref{fig:N1N2}(a)
         & $0.4$ & $0.2$ & $5$ & $1.2$ & $0.35$ & $1.2$ & $0.4383$ & $1.2251$ & $1.1623$ \\
         Figure \ref{fig:N1N2}(b)
         & $0.7$ & $0.3$ & $0.5$ & $50$ & $0.004$ & $1.2$ & $0.406$ & $1.652$ & $1.0063$ \\
         Figure \ref{fig:N1N2}(c)
         & $0.1$ & $0.1$ & $0.1$ & $0.1$ & $0.45$ & $1.1$ & $0.0226$ & $1.0328$ & $1.7044$ \\
         Figure \ref{fig:N1N2}(d)
         & $0.5$ & $0.15$ & $1$ & $0.01$ & $0.3$ & $1.1$ & $0.0023$ & $1.0013$ & $1.1987$\\\hline
    \end{tabular}
    \caption{Parameters used in Figure \ref{fig:N1N2}.}
    \label{tab:parameter}
\end{table}

For comparison, we display the first six dispersion curves in Figure~\ref{fig:N1N2} over the range $k\in[0,\,1]$. It is observed from Figures~\ref{fig:N1N2}(a) and \ref{fig:N1N2}(b) that the two theoretical predictions corresponding to $N=1$ and $N=2$ are in close agreement over the entire range of wavenumbers considered. Moreover, the results for $N=2$ show excellent agreement with the COMSOL calculations, demonstrating the rapid convergence and high accuracy of the Fourier-expansion formulation. Specifically, the maximum error is less than $4.8\%$ in all four panels when $N=2$. In view of this, we fix $N=2$ for all subsequent calculations.


Note that a detailed parametric analysis of the effects of various parameters on the dispersion curves will be presented in the next section. Here, we briefly discuss the fundamental characteristics of these curves for the selected parameter values. In particular, the two lowest branches originate from zero frequency and are therefore identified as acoustic branches, corresponding to a long-wavelength motion where adjacent unit cells deform nearly in phase. By contrast, the higher-order branches possess non-zero frequencies at the center of the Brillouin zone, associated with relative motion between different constituents within the unit cell. Similar features of the dispersion curves for different branches have been widely reported for phononic crystals and periodic elastic composites \citep{lee1972survey,hussein2014dynamics,wang2020tunable}. The pronounced curvature of several branches further indicates strong dispersion, with both the magnitude and sign of the group velocity $\mathrm{d}\omega/\mathrm{d}k$ varying with the wavenumber. At a stationary point of a differentiable dispersion branch, the group velocity vanishes.

In all panels of Figure~\ref{fig:N1N2}, the separation between neighbouring dispersion branches creates frequency intervals in which no propagating wave exists, thereby giving rise to band gaps. This behavior is a well-established characteristic of periodic structures, including soft periodic media \citep{rytov1956acoustical,sun1968continuum,lee1972survey,bertoldi2008mechanically,hussein2014dynamics,wang2020tunable}. In periodic media, band gaps generally arise through Bragg scattering or local-resonance mechanisms. For the structures considered here, where no explicit local resonators are introduced, the observed gaps are primarily associated with Bragg scattering induced by the periodic material contrast. In Figure~\ref{fig:N1N2}(a), where $\zeta=1.2$, the two constituent materials have similar shear moduli, and two narrow band gaps emerge. However, substantially wider band gaps are observed in the other three panels as the modulus contrast increases. This trend is consistent with previous findings for similar periodic bimaterial structures \citep{bigoni2002statics,galich2017elastic,assier2020high}.
More generally, band gap characteristics are governed by both material contrast and periodic geometry. Previous studies have further demonstrated that finite deformation can shift, open, close, or change the width of existing band gaps by altering the unit cell geometry and the incremental elastic moduli \citep{liu2007phononic,bertoldi2008mechanically,wang2013effects,liu2022novel}. Thus, in addition to the stiffness contrast between the constituent materials, pre-deformation provides a potentially effective mechanism for tuning wave propagation in the present soft periodic structure. The individual effects of these governing parameters are examined systematically in the next section.

\subsection{Comparison with Euler-Bernoulli and Timoshenko Beam Theories}\label{Euler-Timoshenko theory}

\begin{figure}[htbp]
    \centering
    {\begin{overpic}[width=0.49\linewidth]{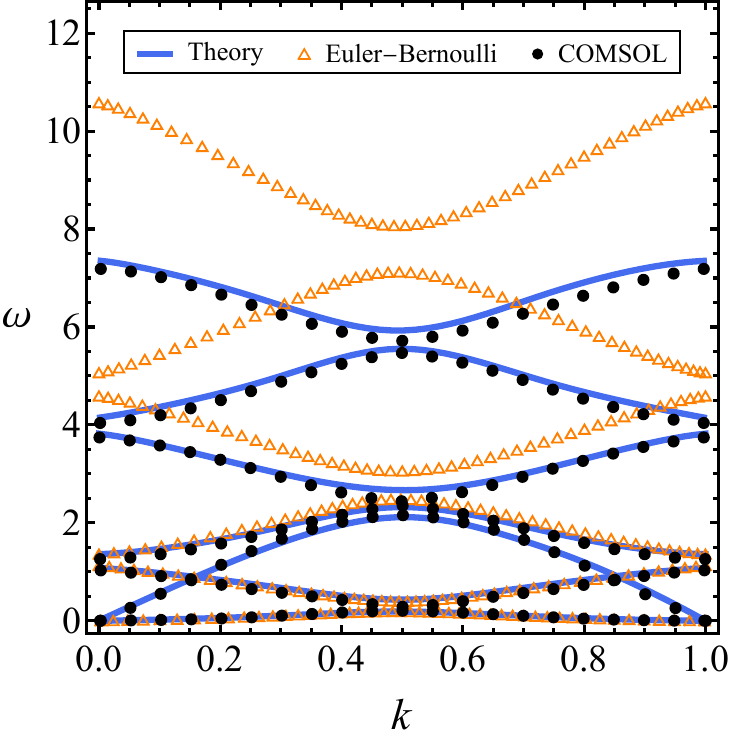}\put(1,100){\large\textbf{(a)}}
        \end{overpic}}
    \hfill
    {\begin{overpic}[width=0.49\linewidth]{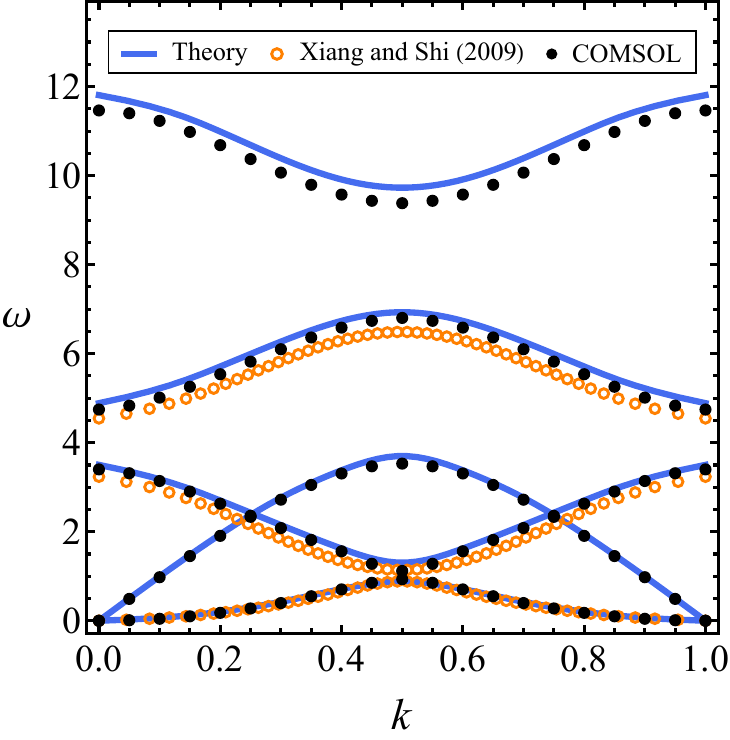}\put(1,100){\large\textbf{(b)}}
        \end{overpic}}
    \caption{Comparisons of the dispersion curves predicted by the present theoretical solution ($N=2$), finite element simulations, and (a) Euler-Bernoulli beam theory; (b) Timoshenko beam theory. The parameters in panel (a) are $\alpha=0.5$, $\beta=0.1$, $\gamma=3$, $\zeta=3$, $\nu=\hat{\nu}=0.35$, and $\Lambda_1=1.0$. For panel (b), we take $\beta=0.25$ and all other parameters are converted from those reported in Table 1 of \citet{xiang2009analysis}: $\alpha=0.5$, $\gamma=3.41$, $\zeta=8.4$, $\nu=\hat{\nu}=0.33$, and $\Lambda_1=1.0$.}
    \label{fig:beam-comparison}
\end{figure}

Bearing in mind that $\beta$ denotes the thickness-to-period ratio of the periodic structure, the limit $\beta\to0$ corresponds to a slender structure. In this limit, the present continuum formulation is expected to approach the predictions of reduced one-dimensional models, such as Euler-Bernoulli or Timoshenko beam theory. To assess this limiting behavior, Figure~\ref{fig:beam-comparison} compares the dispersion curves predicted by the present model with those obtained from these two classical beam theories. Both reduced theories have been widely used to investigate flexural waves and band gaps in periodic beams \citep{mead1986new,lee1990flexural,lee1992flexural,yu2006flexural,xiang2009analysis,liu2012wave}.

Euler-Bernoulli beam theory is generally appropriate for slender beams because it neglects transverse shear deformation and cross-sectional rotary inertia. It typically provides accurate predictions of deflections and natural frequencies when $\beta\ll1$, and the associated dispersion relation is briefly derived in \ref{Appendix-B}. For moderately thick or thick beams, however, these neglected effects become increasingly important and may lead to pronounced discrepancies. In Figure~\ref{fig:beam-comparison}(a), we set $\beta=0.1$, while the remaining parameters are specified in the figure caption. Good agreement is observed in the low-frequency regime. However, the second branch, which is dominated by longitudinal motion, is absent from the Euler-Bernoulli prediction because the flexural beam model does not include an independent axial displacement field. The discrepancy between Euler-Bernoulli theory and the continuum model generally increases with frequency. By contrast, the present theoretical predictions remain in close agreement with the COMSOL results, with errors below $5\%$ for all the branches shown.

We next consider a considerably thicker structure with $\beta=0.25$ and compare the predictions of the present theory with those of Timoshenko beam theory and finite element simulations in Figure~\ref{fig:beam-comparison}(b). The open circles are taken from Figure 5 in \citet{xiang2009analysis}. Because only three dispersion branches were reported in that study, the comparison is restricted to the same three branches. As in the preceding case, the second branch of the continuum model is absent from the Timoshenko prediction because it does not include an independent axial displacement field as well. The discrepancy again increases with frequency, following a trend qualitatively similar to that observed for the Euler-Bernoulli model. Nevertheless, Timoshenko beam theory provides a reasonably accurate description of the three flexural branches considered.

A common feature of both panels in Figure~\ref{fig:beam-comparison} is the increasing deviation of the beam theory predictions from those of the present continuum model and the COMSOL simulations for higher-order modes. This discrepancy occurs even in the absence of pre-stretch. The present model incorporates both flexural and extensional mode families, together with their possible coupling. Neglecting these effects may therefore lead to inaccurate predictions of the locations and widths of band gaps or even to the appearance of spurious band gaps, as observed for the Euler-Bernoulli and Timoshenko beam models. Nevertheless, both reduced theories provide reasonably accurate approximations for the low-frequency branches. In addition, in the long-wavelength limit $k\to0$, the cut-off frequencies become progressively less sensitive to the detailed periodic microstructure. Their limiting behavior can therefore be related to that of an equivalent homogeneous layer. A careful comparison with the leading-order asymptotic results of \citet{nolde2004dispersion} confirms that the corresponding frequencies in Figure~\ref{fig:beam-comparison} approach the expected long-wavelength limits. 


So far, we have validated the present continuum model through comparisons with COMSOL simulations and established reduced beam theories. In the following section, we employ this unified framework to systematically investigate the effects of various material, geometric, and pre-stretch parameters on the wave propagation characteristics of the periodic structure.

\section{Parametric analysis of the dispersion curves}\label{Parametric analysis}

In this section, we investigate the effects of the density ratio $\gamma$, modulus ratio $\zeta$, aspect ratio $\beta$, length ratio $\alpha$, and pre-stretch $\Lambda_1$ on the dispersion characteristics of the periodic structure, with particular emphasis on the width and spectral position of the band gaps. Although these parameters are prescribed independently, their effects on the band structure may be coupled or, under certain conditions, qualitatively similar. Within the framework of linear elasticity and for anti-plane shear waves, \citet{bigoni2002statics} analyzed the band gaps of a similar periodic structure in terms of two dimensionless parameters: the modulus ratio and the shear wave speed ratio between the two constituents. Because the shear wave speed depends on both the shear modulus and mass density, such a parameterization does not distinguish their individual contributions. Here, we therefore treat the modulus and density ratios as independent parameters and adopt a one-factor-at-a-time approach, varying the parameter of interest while holding the remaining four parameters fixed. Previous analysis has shown that Poisson’s ratio $\nu$ (or $\hat{\nu}$) has only a minor influence on the dispersion characteristics \citep{liu2026wave}. Its effect is therefore not examined separately, and $\nu$ will be specified throughout all illustrative examples. Correspondingly, the values of $\hat{\nu}$, $\lambda_1$, and $\hat{\lambda}_1$ can be determined from equations \eqref{eq:continuity-length} and \eqref{eq:continuity-interface}.

 \subsection{Density ratio\textemdash\texorpdfstring{$\gamma$}{gamma}}

\begin{figure}[htbp]
    \centering
    {\begin{overpic}[width=0.325\linewidth]{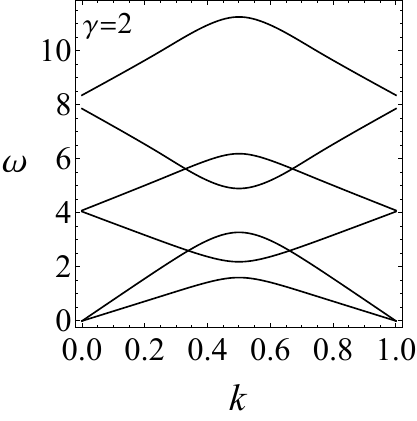}
        \put(-2,100){\large\textbf{(a)}}
    \end{overpic}}
    \hfill
    {\begin{overpic}[width=0.325\linewidth]{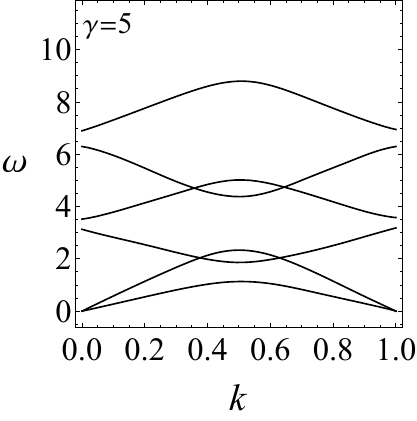}
        \put(-2,100){\large\textbf{(b)}}
    \end{overpic}}
    \hfill
    {\begin{overpic}[width=0.325\linewidth]{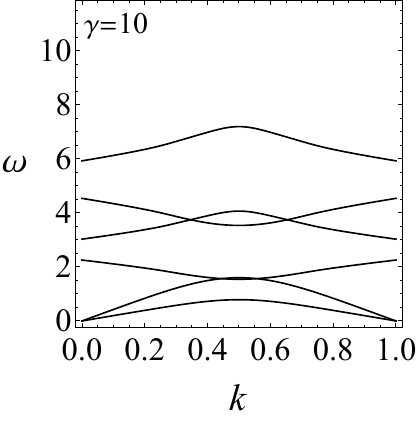}
        \put(-2,100){\large\textbf{(c)}}
    \end{overpic}}
    \caption{Dispersion curves and band gaps of the periodic structure for different values of the density ratio $\gamma$. The remaining parameters are $\alpha=0.4$, $\beta=0.2$, $\zeta=1.2$, $\nu=0.35$, and $\Lambda_1=1.2$. Since equations \eqref{eq:continuity-length} and \eqref{eq:continuity-interface} are independent of $\gamma$, they yield the same values, $\hat{\nu}=0.4383$, $\lambda_1=1.2251$, and $\hat{\lambda}_1=1.1623$, in all three cases.}
    \label{fig:gamma}
\end{figure}

Figure \ref{fig:gamma} shows the dispersion diagrams for $\gamma=2$, $5$, and $10$, with $\alpha=0.4$, $\beta=0.2$, $\zeta=1.2$, $\nu=0.35$, and $\Lambda_1=1.2$. Increasing the density ratio produces a pronounced downward shift of the dispersion curves. For example, the maximum frequency of the sixth branch near $k=0.5$ decreases from approximately $\omega=11.26$ at $\gamma=2$ to $\omega=8.8$ at $\gamma=5$, and further to $\omega=7.21$ at $\gamma=10$. The non-zero cutoff frequencies at $k=0$ and $k=1$ decrease similarly. A high-frequency band gap is present for all three density ratios and shifts progressively toward lower frequencies as $\gamma$ increases. Its approximate frequency range changes from $7.86<\omega<8.36$ for $\gamma=2$ to $6.30<\omega<6.90$ for $\gamma=5$, and then to $4.54<\omega<5.93$ for $\gamma=10$. Moreover, increasing the density contrast opens an additional low-frequency band gap, as shown in Figures \ref{fig:gamma}(b) and \ref{fig:gamma}(c). These results demonstrate that varying $\gamma$ provides an effective means of opening and positioning band gaps without modifying the unit cell geometry, consistent with the established behavior of phononic crystals and periodic laminates \citep{liu2007phononic,wang2020tunable}. For finitely deformed laminates, \citet{galich2017elastic} separately investigated the band gaps associated with shear and pressure waves. The present analysis extends these observations to coupled in-plane modes in a pre-stressed periodic medium with finite thickness.

 \subsection{Modulus ratio\textemdash\texorpdfstring{$\zeta$}{zeta}}

\begin{figure}[htbp]
    \centering
    {\begin{overpic}[width=0.325\linewidth]{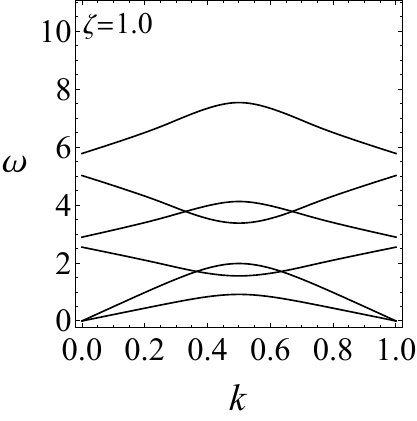}
        \put(-2,100){\large\textbf{(a)}}
    \end{overpic}}
    \hfill
    {\begin{overpic}[width=0.325\linewidth]{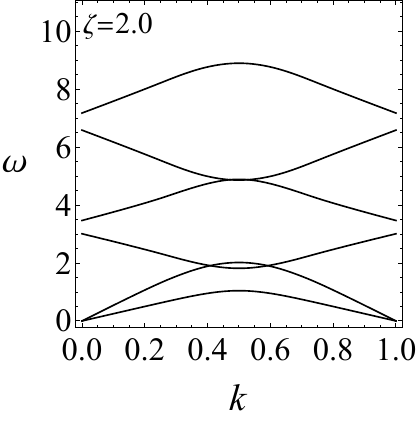}
        \put(-2,100){\large\textbf{(b)}}
    \end{overpic}}
    \hfill
    {\begin{overpic}[width=0.325\linewidth]{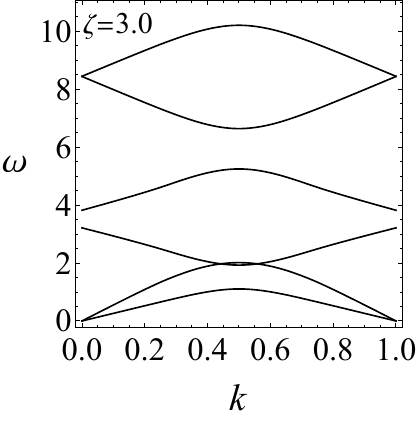}
        \put(-2,100){\large\textbf{(c)}}
    \end{overpic}}
    \caption{Dispersion curves and band gaps of the periodic structure for different values of the modulus ratio $\zeta$. The remaining parameters are $\alpha=0.4$, $\beta=0.2$, $\gamma=5$, $\nu=0.12$, and $\Lambda_1=1.2$. The parameters determined from equations \eqref{eq:continuity-length} and \eqref{eq:continuity-interface} are (a) $\hat{\nu}=0.12$ and $\lambda_1=\hat{\lambda}_1=1.2$; (b) $\hat{\nu}=0.2877$, $\lambda_1=1.2650$, and $\hat{\lambda}_1=1.1026$; (c) $\hat{\nu}=0.4606$, $\lambda_1=1.2952$, and $\hat{\lambda}_1=1.0573$.}\label{fig:zeta}
\end{figure}

Figure \ref{fig:zeta} shows the dispersion curves for different values of the modulus ratio $\zeta$, with $\alpha=0.4$, $\beta=0.2$, $\gamma=5$, $\nu=0.12$, and $\Lambda_1=1.2$ fixed. Rather than considering a large stiffness contrast, we focus here on a relatively narrow range of $\zeta$ to elucidate the sensitivity of the dispersion characteristics to moderate variations in the modulus ratio. In contrast to the effect of the density ratio, increasing $\zeta$ shifts most finite-frequency branches upward. For example, the maximum frequency of the highest branch increases from approximately $7.54$ at $\zeta=1$ to $8.90$ at $\zeta=2$, and further to nearly $10.21$ at $\zeta=3$. More importantly, increasing $\zeta$ progressively separates adjacent branches, demonstrating that a greater stiffness contrast can generate wider band gaps \citep{bigoni2002statics,galich2017elastic}. At $\zeta=1$, the two constituent materials have the same shear modulus, and only two relatively narrow band gaps are observed. At $\zeta=2$, the upper branches become more clearly separated, whereas at $\zeta=3$, a wide band gap opens between the fourth and fifth branches. Meanwhile, the low-frequency band gap becomes increasingly pronounced as $\zeta$ increases. Similar widening of band gaps with increasing modulus contrast has been reported for phononic crystals \citep{kushwaha1993acoustic,kushwaha1994theory,zhou2009effects,liu2007phononic}. For finitely deformed hyperelastic laminates, \citet{galich2017elastic} likewise demonstrated that increasing the shear modulus contrast can produce wide, low-frequency band gaps for shear waves.

We further emphasize that $\zeta=1$ does not necessarily correspond to a dynamically homogeneous medium, because the two constituents may still have different densities or compressibilities. The persistence of band gaps or branch splitting at $\zeta=1$ is therefore not anomalous as periodic variations in inertia can still scatter waves. The dispersion curves reduce to those of a homogeneous medium only when all relevant material properties in the current configuration become identical.

\subsection{Aspect ratio\textemdash\texorpdfstring{$\beta$}{beta}}

\begin{figure}[htbp]
    \centering
    {\begin{overpic}[width=0.325\linewidth]{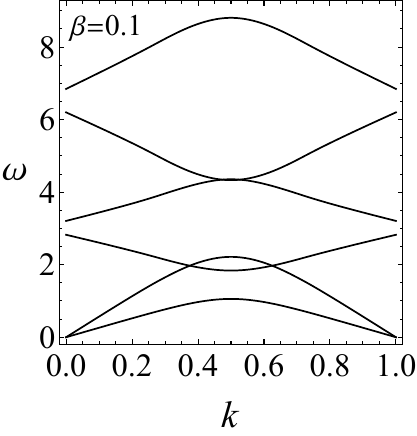}
        \put(-2,100){\large\textbf{(a)}}
    \end{overpic}}
    \hfill
    {\begin{overpic}[width=0.325\linewidth]{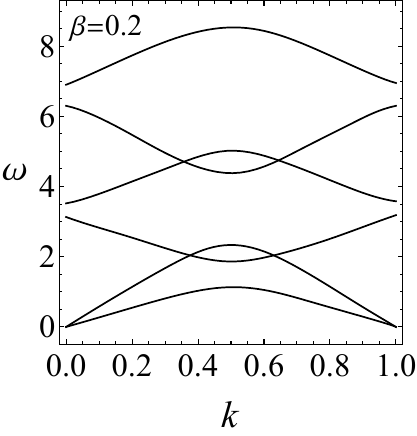}
        \put(-2,100){\large\textbf{(b)}}
    \end{overpic}}
    \hfill
    {\begin{overpic}[width=0.325\linewidth]{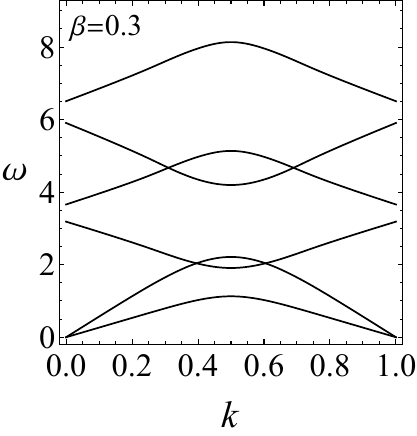}
        \put(-2,100){\large\textbf{(c)}}
    \end{overpic}}
    \caption{Dispersion curves and band gaps of the periodic structure for different values of the aspect ratio $\beta$. The remaining parameters are $\alpha=0.4$, $\gamma=5$, $\zeta=1.2$, $\nu=0.35$, and $\Lambda_1=1.2$. Since equations \eqref{eq:continuity-length} and \eqref{eq:continuity-interface} are independent of $\beta$, they yield the same values, $\hat{\nu}=0.4383$, $\lambda_1=1.2251$, and $\hat{\lambda}_1=1.1623$, in all three cases.}
    \label{fig:beta}
\end{figure}

The influence of the aspect ratio has received relatively little attention in previous studies. In the limit $\beta\to\infty$, the present model can recover either a periodic half-space, when one free surface is retained, or an infinite periodic medium. Recently, \citet{fu2027wave} performed a comprehensive analysis of surface waves in incompressible periodic half-spaces using Stroh formalism. They derived both the exact (but numerically determined) and asymptotic solutions for dispersion curves. In particular, the upper surface of the unit cell in that study is not entirely traction-free as an additional surface traction is necessary to maintain piecewise pre-deformation. In this work, we are mainly concerned with Lamb-type in-plane waves while the lateral surface traction is removed.

Figure \ref{fig:beta} presents the dispersion curves for $\beta=0.1$, $0.2$, and $0.3$, with $\alpha=0.4$, $\gamma=5$, $\zeta=1.2$, $\nu=0.35$, and $\Lambda_1=1.2$ fixed. In all three cases, two band gaps are observed: one between the third and fourth dispersion branches and the other between the fifth and sixth branches. Both the spectral positions and widths of these band gaps are only marginally affected by variations in $\beta$. Nevertheless, the fourth and fifth branches exhibit a noticeable relative displacement. As $\beta$ approaches $0.1$, these two branches move closer together. Their near-tangential contact in Figure \ref{fig:beta}(a) suggests that a degeneracy point may occur for a value of $\beta$ close to $0.1$. This feature will be examined in Section \ref{Discussion}.

\subsection{Pre-stretch\textemdash\texorpdfstring{$\Lambda_1$}{Lambda1}}

\begin{figure}[htbp]
    \centering
    {\begin{overpic}[width=0.325\linewidth]{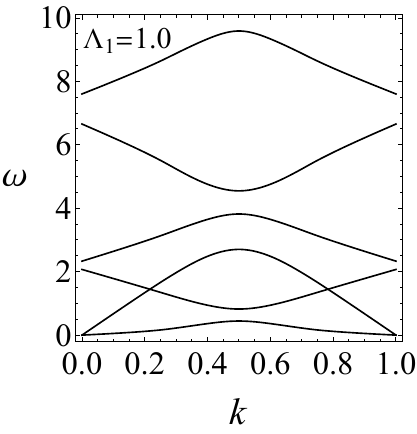}
        \put(-3,97){\large\textbf{(a)}}
    \end{overpic}}
    \hfill
    {\begin{overpic}[width=0.325\linewidth]{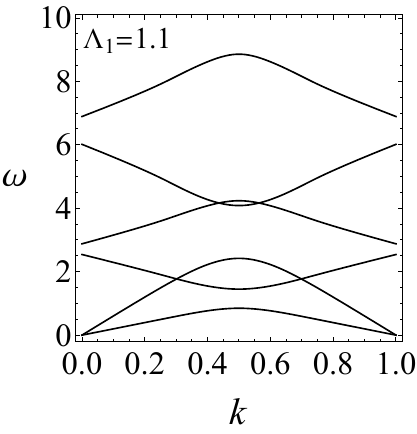}
        \put(-3,97){\large\textbf{(b)}}
    \end{overpic}}
    \hfill
    {\begin{overpic}[width=0.325\linewidth]{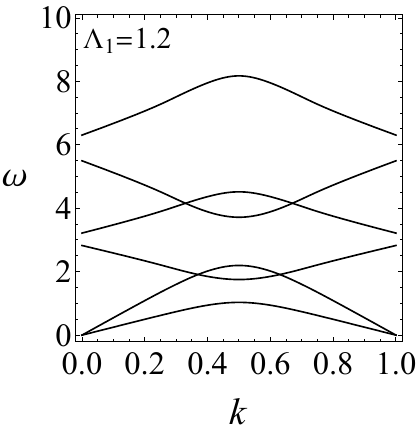}
        \put(-3,97){\large\textbf{(c)}}
    \end{overpic}}

    \caption{Dispersion curves and band gaps of the periodic structure for different values of the pre-stretch $\Lambda_1$. The remaining parameters are $\alpha=0.4$, $\beta=0.2$, $\gamma=5$, $\zeta=1$, and $\nu=0.35$. Since $\zeta=1$, it follows that $\hat{\nu}=0.35$ and $\lambda_1=\hat{\lambda}_1=\Lambda_1$ in all three cases.}
    \label{fig:Lambda}
\end{figure}

Pre-stress can have a pronounced influence on wave propagation in soft materials \citep{rogerson1995asymptotic,rogerson1997some,fu1999nonlinear,rogerson2000effect,ogden2007incremental,kayestha2010time,galich2017elastic,liu2026impact,liu2026wave}. In this subsection, we investigate the effect of the pre-stretch $\Lambda_1$ on the dispersion characteristics of the periodic structure. Figure \ref{fig:Lambda} compares the undeformed state ($\Lambda_1=1$) with two states of tensile pre-stretch ($\Lambda_1=1.1$ and $1.2$) for fixed values of $\alpha=0.4$, $\beta=0.2$, $\gamma=5$, $\zeta=1$, and $\nu=0.35$. In these cases, the two constituents have the same shear modulus but different densities. Accordingly, the Poisson’s ratio of material $2$ is $\hat{\nu}=0.35$, while the stretches satisfy $\lambda_1=\hat{\lambda}_1=\Lambda_1$ in all cases. Overall, the dispersion branches shift toward lower frequencies as $\Lambda_1$ increases. In particular, the band gap spanning approximately $3.83<\omega<4.55$ in Figure \ref{fig:Lambda}(a) closes when $\Lambda_1$ increases to $1.1$. Nevertheless, two band gaps remain present in each panel, indicating that pre-stretch not only shifts the overall spectrum but also induces the closure, opening, and redistribution of individual band gaps. Similar behavior has been reported in previous studies, which demonstrated that pre-deformation can shift band gaps toward either higher or lower frequencies by modifying both the unit cell geometry and the incremental stiffness \citep{bertoldi2008mechanically,bertoldi2008wave,wang2013effects}.

Near $k=0.5$, several intermediate branches approach one another closely, most notably around $\omega\approx4.16$ for $\Lambda_1=1.1$ in Figure \ref{fig:Lambda}(b). This behavior suggests that pre-stretch may tune the system toward a degeneracy or mode-interaction point. Determining whether these branches cross, undergo avoided crossing, or exchange their modal character requires tracking their eigenvectors as functions of both $k$ and $\Lambda_1$. Such an analysis would reveal whether finite deformation can be used to control modal interaction and hybridization, beyond merely shifting the frequencies of the dispersion branches.

\subsection{Length ratio\textemdash\texorpdfstring{$\alpha$}{alpha}}

\begin{figure}[htbp]
    \centering
    {\begin{overpic}[width=0.325\linewidth]{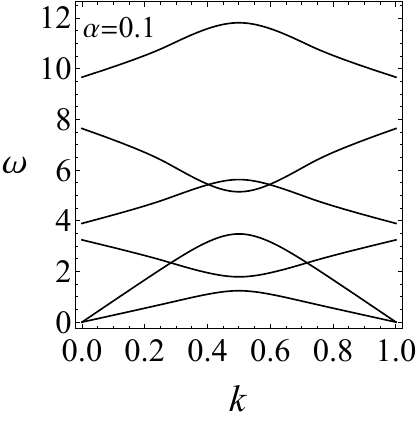}
        \put(-3,97){\large\textbf{(a)}}
    \end{overpic}}
    \hfill
    {\begin{overpic}[width=0.325\linewidth]{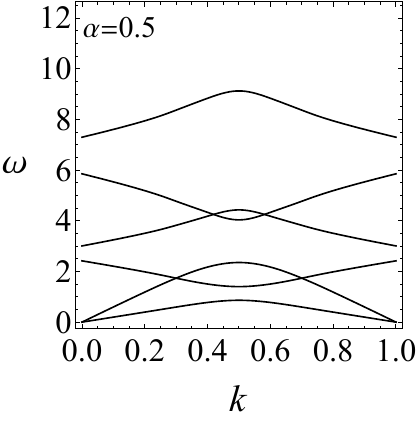}
        \put(-3,97){\large\textbf{(b)}}
    \end{overpic}}
    \hfill
    {\begin{overpic}[width=0.325\linewidth]{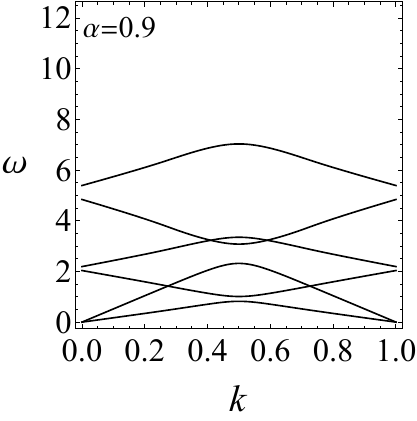}
        \put(-3,97){\large\textbf{(c)}}
    \end{overpic}}

    \caption{Dispersion curves and band gaps of the periodic structure for different values of the length ratio $\alpha$. The remaining parameters are $\beta=0.2$, $\gamma=5$, $\zeta=1.2$, $\nu=0.35$, and $\Lambda_1=1.1$. The parameters determined from equations \eqref{eq:continuity-length} and \eqref{eq:continuity-interface} are (a) $\hat{\nu}=0.4293$, $\lambda_1=1.1028$, and $\hat{\lambda}_1=1.0751$; (b) $\hat{\nu}=0.4304$, $\lambda_1=1.1156$, and $\hat{\lambda}_1=1.0844$; (c) $\hat{\nu}=0.4317$, $\lambda_1=1.1324$, and $\hat{\lambda}_1=1.0964$.}
    \label{fig:alpha}
\end{figure}

Finally, we examine how the volume fractions of the two constituent materials affect the dispersion characteristics and band gaps. Figure~\ref{fig:alpha} presents the dispersion curves for $\alpha=0.1$, $0.5$, and $0.9$, with $\beta=0.2$, $\gamma=5$, $\zeta=1.2$, $\nu=0.35$, and $\Lambda_1=1.1$ held fixed. Varying $\alpha$ changes the relative proportions of the two materials and, through the associated pre-deformation, the dependent material parameters. These changes modify the stiffness and inertia distributions within the unit cell, substantially altering the dispersion curves. As $\alpha$ increases, the finite-frequency branches shift downward, while the separation between the two upper branches decreases and moves toward lower frequencies. The pronounced separation observed at $\alpha=0.1$ is reduced at $\alpha=0.5$ and becomes relatively narrow at $\alpha=0.9$. These results demonstrate that both the position and width of the band gap can be regulated by the volume fractions of the two materials in the unit cell.

We further point out that, over the complete range $0<\alpha<1$, the dependence of the band gap width is generally expected to be non-monotonic. In either homogeneous limit, $\alpha\to0$ or $\alpha\to1$, one constituent disappears and Bragg scattering arising from material contrast vanishes. The exact dispersion relation derived by \citet{rytov1956acoustical} for periodic laminates relates this dependence to the impedance mismatch and phase delays accumulated in the two layers. Similarly, Figure $11$ of \citet{galich2017elastic} illustrates the non-monotonic dependence of band-gap width on constituent volume fraction. The present study focuses on developing a general framework for determining dispersion relations in a simple yet representative periodic structure. A systematic search for the value of $\alpha$ that maximizes the width of a specified band gap lies beyond the scope of the present study and will be pursued in future work alongside other related questions.

\section{Discussion and extensions}\label{Discussion}

The parametric analysis in Section~\ref{Parametric analysis} shows that two dispersion branches may approach, intersect, or separate as a control parameter varies. The critical state occurs when two branches become tangent, corresponding to a repeated eigenvalue of the governing eigenvalue problem and hence to a degeneracy point \citep{berry1984diabolical,zak1989berry,xiao2014surface,wang2015topological}. Identifying such points generally requires an extensive search of the parameter space, which can be computationally demanding when based solely on numerical simulations. In Section~\ref{Identification of degeneracy points}, we use the theoretical framework developed in Section~\ref{Dispersion relation} to determine these critical parameter values efficiently and systematically. Although the continuum model is formulated consistently within nonlinear elasticity, its present formulation imposes restrictive compatibility conditions on the properties of the two constituent materials through equations~\eqref{eq:continuity-length} and~\eqref{eq:continuity-interface}. These conditions ensure a peicewise homogeneous pre-deformation, on which the subsequent incremental analysis is based, but limit the range of material combinations that the model can accommodate. To assess its applicability beyond these restrictions, Section~\ref{Relaxed version of the continuity conditions} examines the relaxation of the interface compatibility conditions within the unit cell and evaluates the accuracy and applicability of the resulting predictions.

\subsection{Identification of degeneracy points}\label{Identification of degeneracy points}

The dispersion curves presented in Section~\ref{Parametric analysis} reveal that two adjacent branches may approach and eventually touch as a material, geometric, or loading parameter varies. We now determine the critical parameter values at which such contacts occur. To formulate the degeneracy condition, we express the $j$th dispersion branch implicitly as
\begin{equation}
\det\mathbf{G}=0:\equiv \Omega^{(j)}(\omega^{(j)},\,k)=0,
\end{equation}
where $\omega^{(j)}$ denotes the frequency of the $j$th mode. Here, we consider the first six modes, so $j\in\{1,2,3,4,5,6\}$.

\begin{figure}[htbp]
    \centering
    {\begin{overpic}[width=0.49\linewidth]{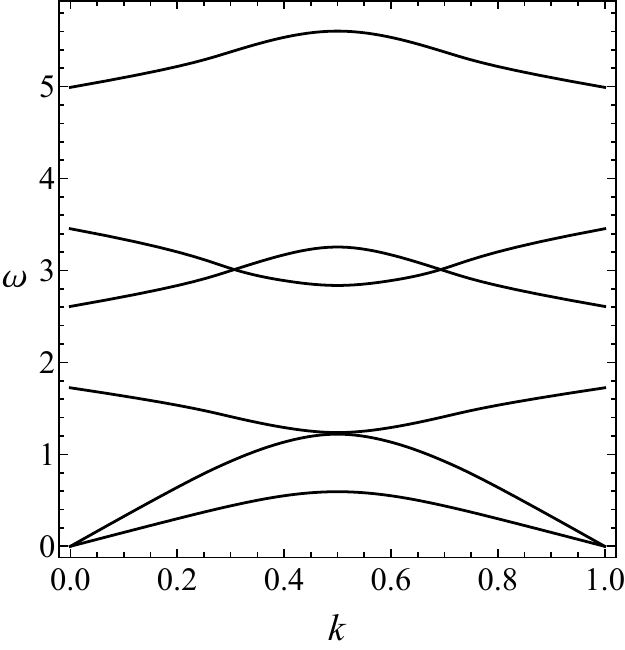}\put(0,100){\large\textbf{(a)}}
        \end{overpic}}
    \hfill
    {\begin{overpic}[width=0.49\linewidth]{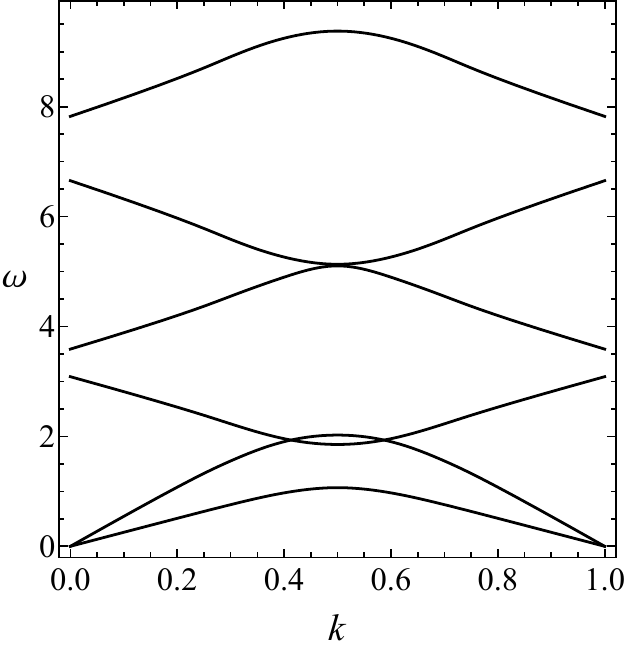}\put(0,100){\large\textbf{(b)}}
        \end{overpic}}
        
    \vspace{5.0ex} %

    {\begin{overpic}[width=0.49\linewidth]{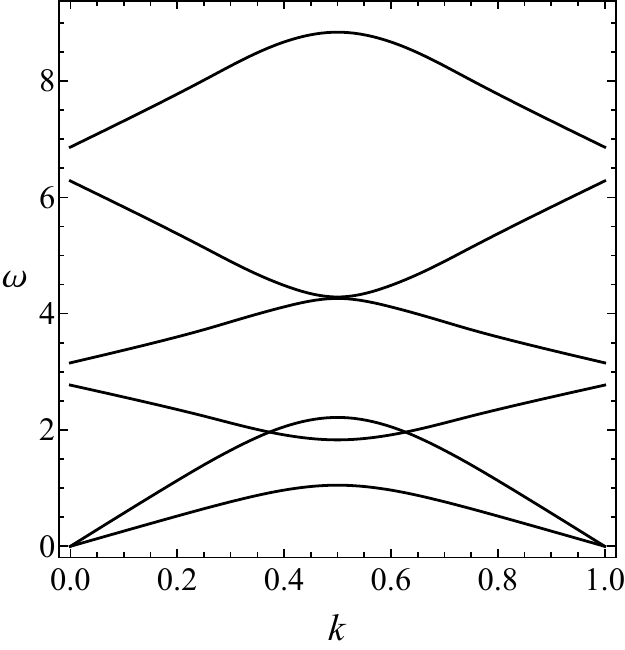}\put(0,100){\large\textbf{(c)}}
        \end{overpic}}
    \hfill \ 
    {\begin{overpic}[width=0.49\linewidth]{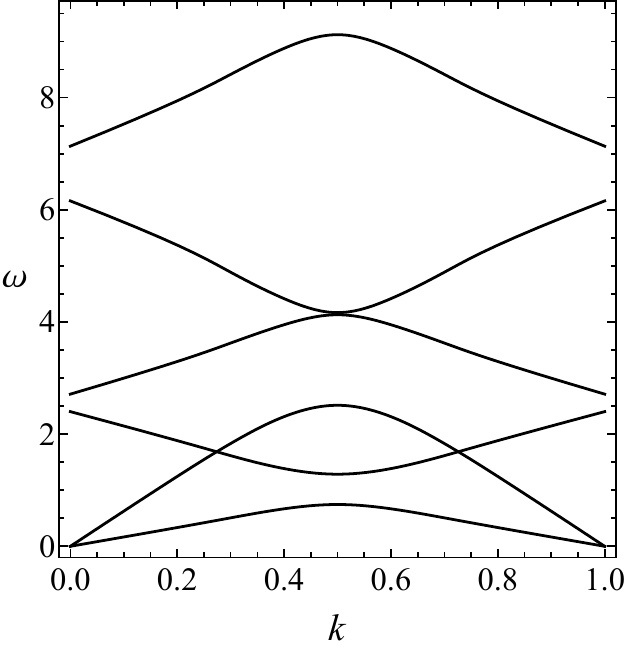}\put(0,100){\large\textbf{(d)}}
        \end{overpic}}
        
    \caption{Dispersion curves exhibiting degeneracy points at $k=0.5$: (a) $\gamma_\mathrm{d}^{(2)}=17.957$ for $\alpha=0.4$, $\beta=0.2$, $\zeta=1.2$, $\nu=0.35$, and $\Lambda_1=1.2$; (b) $\zeta_\mathrm{d}^{(4)}=2.281$ for $\alpha=0.4$, $\beta=0.2$, $\gamma=5$, $\nu=0.12$, and $\Lambda_1=1.2$; (c) $\beta_\mathrm{d}^{(4)}=0.072$ for $\alpha=0.4$, $\gamma=5$, $\zeta=1.2$, $\nu=0.35$, and $\Lambda_1=1.2$; and (d) $\Lambda_{1\mathrm{d}}^{(4)}=1.064$ for $\alpha=0.4$, $\beta=0.2$, $\gamma=5$, $\zeta=1.0$, and $\nu=0.35$. The corresponding parameters determined from equations \eqref{eq:continuity-length} and \eqref{eq:continuity-interface} are (a, c) $\hat{\nu}=0.4383$, $\lambda_1=1.2251$, and $\hat{\lambda}_1=1.1623$; (b) $\hat{\nu}=0.3366$, $\lambda_1=1.2755$, and $\hat{\lambda}_1=1.0867$; and (d) $\hat{\nu}=0.35$ and $\lambda_1=\hat{\lambda}_1=1.064$.}\label{fig:degeneracy}
\end{figure}

Figures~\ref{fig:zeta} and \ref{fig:beta} indicate that two adjacent branches may meet or separate at the Brillouin zone boundary, i.e., $k=0.5$. We therefore focus on degeneracy points at this wavenumber. Taking the density ratio $\gamma$ as the control parameter while holding the remaining parameters fixed, we determine its critical value $\gamma_\mathrm{d}^{(j)}$ by requiring the two branches to share a common frequency $\omega_\mathrm{d}^{(j)}$. Here and henceforth, the subscript $\mathrm{d}$ denotes a degeneracy point, while the superscript $^{(j)}$ identifies the pair of branches involved, namely, the $j$th and $(j+1)$th branches. Accordingly, the degeneracy condition is
\begin{equation}
\left\{\begin{aligned}
   &\Omega^{(j)}(\omega_\mathrm{d}^{(j)},\,k,\,\gamma_\mathrm{d}^{(j)})=0, \\
   &\Omega^{(j+1)}(\omega_\mathrm{d}^{(j)},\,k,\,\gamma_\mathrm{d}^{(j)})=0,
\end{aligned}\right.
\qquad \text{at}\quad k=0.5.
\end{equation}
Solving these two equations yields the critical density ratio $\gamma_\mathrm{d}^{(j)}$ and the corresponding frequency $\omega_\mathrm{d}^{(j)}$. The same procedure can be applied with the modulus ratio $\zeta$, the aspect ratio $\beta$, or the pre-stretch $\Lambda_1$ as the control parameter to determine the corresponding critical value at which a degeneracy point occurs.

Figure~\ref{fig:degeneracy} presents representative dispersion curves at the critical parameter values obtained using the procedure described above. In Figure~\ref{fig:degeneracy}(a), the second and third branches meet at $k=0.5$ when $\gamma_\mathrm{d}^{(2)}=17.957$, with $\alpha=0.4$, $\beta=0.2$, $\zeta=1.2$, $\nu=0.35$, and $\Lambda_1=1.2$. The corresponding degeneracy frequency is approximately $\omega_\mathrm{d}^{(2)}=1.22$. Once $\gamma>\gamma_\mathrm{d}^{(2)}$, a new band gap can be generated between the $2$nd and $3$rd branches. Figures~\ref{fig:degeneracy}(b)-(d) show contacts between the fourth and fifth branches, obtained by varying the modulus ratio, aspect ratio, and pre-stretch, respectively. The critical values are $\zeta_\mathrm{d}^{(4)}=2.281$, $\beta_\mathrm{d}^{(4)}=0.072$, and $\Lambda_{1\mathrm{d}}^{(4)}=1.064$, with corresponding degeneracy frequencies of approximately $5.14$, $4.27$, and $4.13$. With the other parameters held fixed in each case, a band gap opens between the fourth and fifth branches for $\zeta>\zeta_\mathrm{d}^{(4)}$, $\beta<\beta_\mathrm{d}^{(4)}$, or $\Lambda_1<\Lambda_{1\mathrm{d}}^{(4)}$. The remaining prescribed parameters are listed in the figure caption, while the dependent material parameters and stretches are determined consistently from equations \eqref{eq:continuity-length} and \eqref{eq:continuity-interface}.

For each case shown, the local maximum of the lower branch coincides with the local minimum of the upper branch at $k=0.5$, closing their frequency separation at the Brillouin zone boundary. In addition, the illustrated contacts are tangential. We also note that more degeneracy points are possible in the center of the Brillouin zone, i.e., $k=0$, as shown in Figure \ref{fig:gamma}(a), which can be determined by the same solution procedure outlined above.

These results demonstrate that degeneracy points can be reached by varying material contrast, geometry, or applied deformation. The density and modulus ratios alter the relative inertial and elastic contributions of the two constituents, while the aspect ratio modifies the influence of transverse confinement on the modal response. Pre-stretch changes both the deformed geometry and the incremental elastic moduli, allowing adjacent branches to be brought into contact through mechanical loading. In particular, Figure~\ref{fig:degeneracy}(d) shows that such a contact can occur even when the constituents have equal shear moduli, namely, $\zeta=1$. The proposed framework thus provides a systematic way of locating critical branch contacts.

Identifying degeneracy points provides a starting point for investigating topological transitions in periodic elastic structures. In one-dimensional periodic systems, the geometrical properties of an isolated Bloch band can be characterized by its Zak phase \citep{zak1989berry}. As a control parameter passes through a critical value, a band gap may close and reopen, accompanied by an exchange of the symmetry character of the modes bounding the gap. Such band inversion can be associated with changes in the Zak phases and, under appropriate symmetry conditions, a transition between topologically distinct configurations. This connection has been demonstrated in periodic acoustic systems \citep{xiao2015geometric} and investigated both theoretically and experimentally for longitudinal and bending waves in one-dimensional elastic phononic crystals \citep{yin2018band}.

Of particular relevance to the present work, \citet{chen2021low} demonstrated mechanically tunable topological interface states in soft phononic cylinders within the framework of nonlinear elasticity and incremental theory. Subsequent studies have explored topological phenomena in phononic beams operating in the sub-wavelength regime \citep{park2023topological,park2025phononic}. More recently, \citet{carta2026flexural} established a mapping between constrained continuous flexural waveguides and the Su-Schrieffer-Heeger model, clarifying how symmetry and boundary conditions govern the existence and localization of edge and interface modes. Together, these studies motivate extending the present analysis from locating degeneracy points to examining the associated eigenmodes and topological invariants.

 \subsection{Relaxing the continuity conditions}\label{Relaxed version of the continuity conditions}

In the continuum model presented in Section~\ref{Application}, the two constituent materials are assumed to remain perfectly bonded during pre-stretching, and the pre-deformation is taken to be piecewise homogeneous within the unit cell to facilitate the theoretical analysis. For compressible materials, these assumptions lead to the three equations given in \eqref{eq:continuity-length} and \eqref{eq:continuity-interface}. As a result, the material parameters of the two constituents cannot be chosen independently. We now examine whether the proposed theoretical framework can accurately predict wave dispersion when the shear moduli and Poisson’s ratios of the two constituent materials are chosen independently.

Recall that equation $\eqref{eq:stretches}_2$ ensures that the lateral surface remains flat after pre-stretching and directly yields equation $\eqref{eq:continuity-interface}_1$. The remaining conditions, \eqref{eq:continuity-length} and $\eqref{eq:continuity-interface}_2$, enforce the prescribed axial stretch of the unit cell and continuity of interfacial traction, respectively. To formulate a relaxed version of these conditions, we remove the constraint imposed by $\eqref{eq:stretches}_2$, or equivalently $\eqref{eq:continuity-interface}_1$. We therefore introduce an independent parameter $\hat{\lambda}_2$ to denote the principal stretch of material $2$ in the $X_2$-direction. In the preceding analysis, this stretch is constrained to equal $\lambda_2$ to preserve the flat lateral surface of the pre-stretched unit cell. Once all material and geometrical parameters are prescribed, we first solve for $\lambda_1$ and $\hat{\lambda}_1$ from equations \eqref{eq:continuity-length} and $\eqref{eq:continuity-interface}_2$. Correspondingly, the lateral stretches $\lambda_2$ and $\hat{\lambda}_2$ can be obtained from $\eqref{eq:interface}_1$ and  $\eqref{eq:interface}_2$, respectively.

When $\lambda_2=\hat{\lambda}_2$, the deformed unit cell has a uniform thickness $h=\lambda_2H$. Once this condition is relaxed, an effective thickness must be introduced into the calculation procedure. We consider three possible choices:
\begin{equation}
    h=\left\{\begin{aligned}
       & h_1=\lambda_2H,\\
       & h_2=\hat{\lambda}_2H,\\
       & \tilde{h}=\frac{h_1 l_1 \lambda_2+h_2 l_2 \hat{\lambda}_2}{l_1 \lambda_2+l_2 \hat{\lambda}_2}
       =\frac{(1-\alpha)\lambda_1\lambda_2^2+\alpha\hat{\lambda}_1\hat{\lambda}_2^2}{(1-\alpha)\lambda_1\lambda_2+\alpha\hat{\lambda}_1\hat{\lambda}_2}H.
    \end{aligned}\right.
    \label{eq:effective-h}
\end{equation}
The first two choices correspond to the deformed thicknesses of the individual constituents, whereas $\tilde{h}$ is their average weighted by the deformed volume fractions, as obtained from equations \eqref{eq:deformed-geometry} and $\eqref{eq:ratio-parameters}_1$. All three choices recover the exact uniform thickness when $\lambda_2=\hat{\lambda}_2$.

\begin{figure}[htbp]
    \centering
    {\begin{overpic}[ width=0.47\linewidth,
    height=0.38\linewidth]{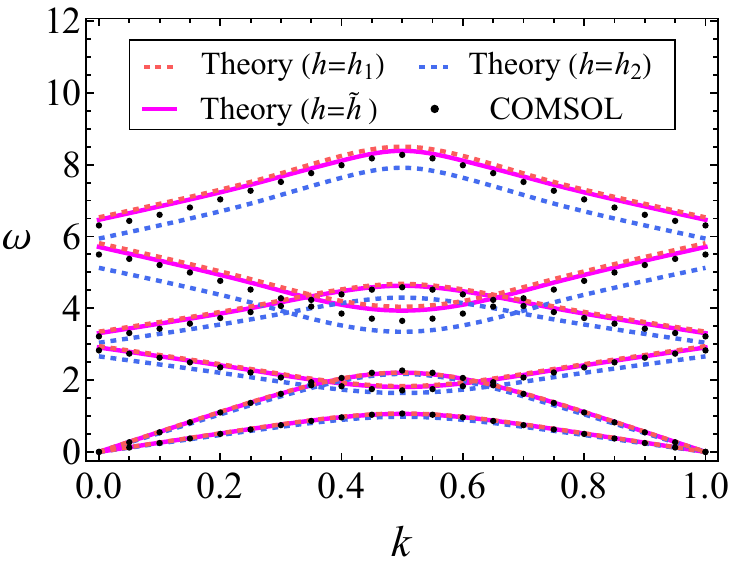}\put(-2,78){\large\textbf{(a)}}
    \end{overpic}}
    \quad
    {\begin{overpic}[width=0.45\linewidth,
    height=0.37\linewidth]{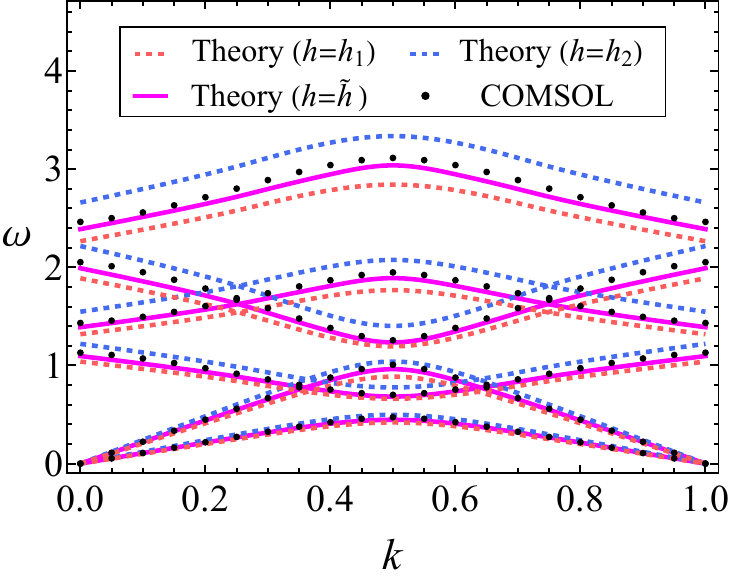}\put(-2,80){\large\textbf{(b)}}
    \end{overpic}}
    {\begin{overpic}[width=0.475\linewidth,
    height=0.38\linewidth]{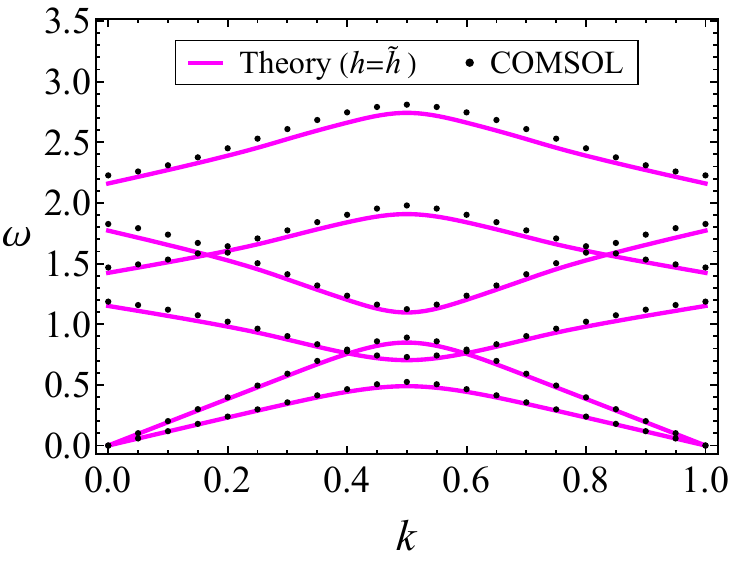}\put(-2,78){\large\textbf{(c)}}
    \end{overpic}}
    {\begin{overpic}[width=0.47\linewidth,
    height=0.37\linewidth]{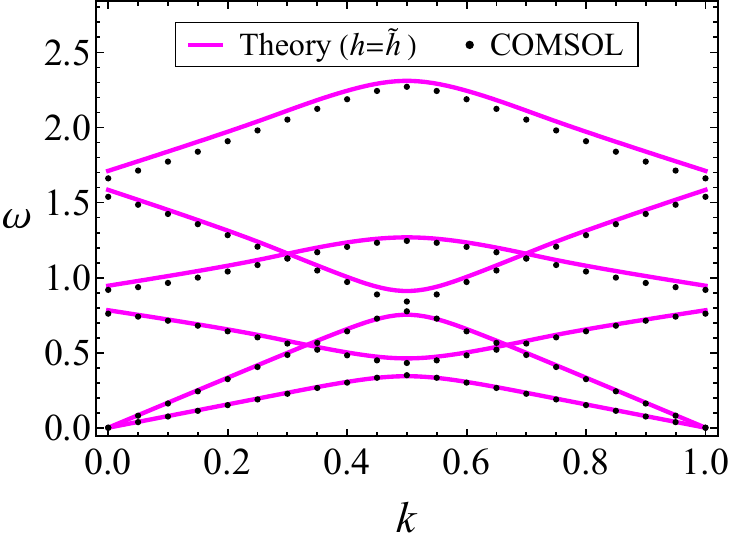}\put(1,77){\large\textbf{(d)}}
    \end{overpic}}\vspace{2mm}
    \hspace*{3.5mm}{\begin{overpic}[width=0.46\linewidth,
    height=0.37\linewidth]{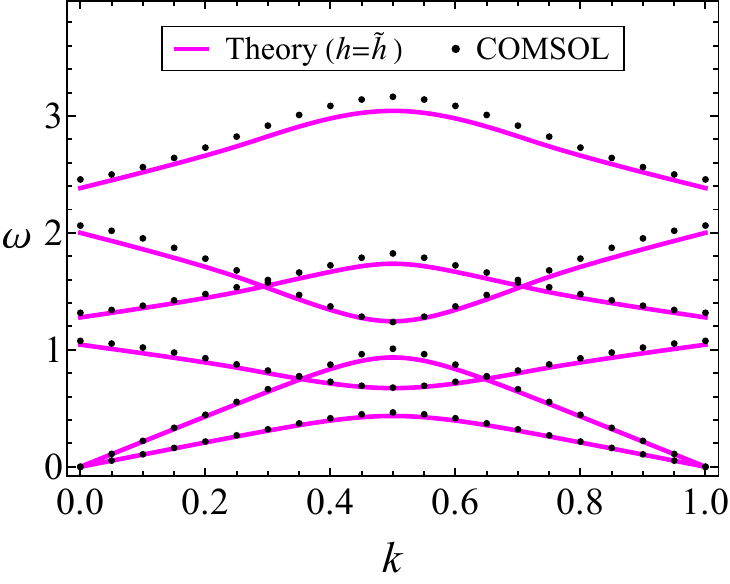}\put(-5,81){\large\textbf{(e)}}
    \end{overpic}}\hspace{2mm}
    {\begin{overpic}[width=0.46\linewidth,
    height=0.37\linewidth]{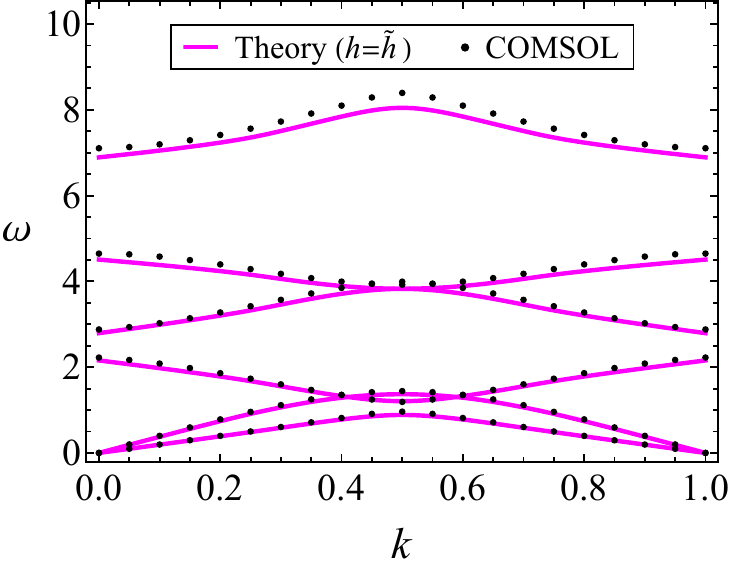}\put(0,80){\large\textbf{(f)}}
    \end{overpic}}      
    \caption{Comparison of dispersion curves predicted using the effective thickness choices in equation \eqref{eq:effective-h} with COMSOL simulations. The prescribed parameters are (a) $\alpha=0.4$, $\beta=0.2$, $\gamma=5$, $\zeta=1$, $\nu=0.35$, $\hat{\nu}=0.1$, and $\Lambda_1=1.2$; (b) $\alpha=0.4$, $\beta=0.2$, $\gamma=5$, $\zeta=0.1$, $\nu=\hat{\nu}=0.35$, and $\Lambda_1=1.2$; (c) as in (b), except $\Lambda_1=1.3$; (d) as in (b), except $\alpha=0.7$; (e) as in (b), except $\beta=0.1$; and (f) as in (b), except $\gamma=0.5$. The corresponding principal stretches obtained from equations \eqref{eq:continuity-length} and $\eqref{eq:continuity-interface}_2$ are (a) $\lambda_1=1.1764$, $\hat{\lambda}_1=1.2353$, $\lambda_2=0.9091$, and $\hat{\lambda}_2=0.9699$; (b, e, f) $\lambda_1=1.0341$, $\hat{\lambda}_1=1.4489$, $\lambda_2=0.9818$, and $\hat{\lambda}_2=0.7883$; (c) $\lambda_1=1.0468$, $\hat{\lambda}_1=1.6799$, $\lambda_2=0.9751$, and $\hat{\lambda}_2=0.7041$; and (d) $\lambda_1=1.0230$, $\hat{\lambda}_1=1.2759$, $\lambda_2=0.9877$, and $\hat{\lambda}_2=0.8622$. Cases (b), (e), and (f) share the same principal stretches because the pre-deformation is independent of $\beta$ and $\gamma$.}
    \label{fig:weakconsraints}
\end{figure}

Figure~\ref{fig:weakconsraints} compares the dispersion curves predicted using the effective thicknesses defined in equation \eqref{eq:effective-h} with COMSOL simulations. In all simulations, displacement continuity is enforced across the interface, causing the lateral surface to bend under the applied pre-stretch. The prescribed parameters are listed in the figure caption. Panels (a) and (b) assess the influence of choosing $h_1$, $h_2$, or $\tilde{h}$. In panel (a), the two materials have equal shear moduli but different Poisson's ratios, leading to unequal transverse stretches, $\lambda_2=0.9123$ and $\hat{\lambda}_2=0.9594$. The corresponding volume-weighted thickness is $\tilde{h}\approx0.9323H$. All three choices give similar predictions for the lowest branches, while their differences become more pronounced for the higher-order modes. Panel (b) considers equal Poisson's ratios and a substantial modulus contrast, $\zeta=0.1$. Despite having the same Poisson's ratio, the constituents undergo different axial stretches and hence markedly different transverse contractions, with $\lambda_2=0.9832$ and $\hat{\lambda}_2=0.7941$. In both panels, the volume-weighted thickness $\tilde{h}$ provides the closest overall agreement with the COMSOL results. We therefore adopt $\tilde{h}$ as the effective thickness in the remaining panels.

Compared with panel (b), increasing the pre-stretch to $\Lambda_1=1.3$ in panel (c) produces a greater mismatch between the transverse stretches, which become $\lambda_2=0.9778$ and $\hat{\lambda}_2=0.7194$. Nevertheless, the effective thickness approximation continues to capture the main features of the dispersion curves. In panel (d), with $\alpha=0.7$, we also observe good agreement when the relative lengths of the two constituents are varied.

Panels (e) and (f) examine the effects of the aspect ratio and density ratio, respectively. Since neither $\beta$ nor $\gamma$ enters equations \eqref{eq:continuity-length} and $\eqref{eq:continuity-interface}_2$, both cases have the same principal stretches and normalized effective thickness $\tilde{h}/H$ as in panel (b). The good agreement between the theoretical predictions and COMSOL simulations in these cases further supports the applicability of the approximation over the range of material and geometrical parameters examined. Nevertheless, the proposed thickness averaging remains an effective geometrical approximation, replacing unequal constituent thicknesses with a single representative value. Systematic treatments of finite-frequency effective behavior, such as the high-frequency homogenization framework of \citet{craster2010high}, explicitly incorporate information about the underlying cell modes. Such approaches provide a useful reference for developing a more rigorous effective description and assessing the limitations of the present averaging rule.

\FloatBarrier
\section{Conclusion}\label{Conclusion}

We have studied how finite pre-deformation and material periodicity jointly govern wave dispersion in metastructures comprising periodically alternating compressible hyperelastic materials. We developed a continuum model for small-amplitude in-plane wave propagation in finitely prestressed solids by applying the classical plane wave expansion method to the incremental equations of nonlinear elasticity \citep{kushwaha1993acoustic,kushwaha1994theory,ogden2007incremental}. Focusing on a unit cell, we combined Floquet-Bloch theory \citep{floquet1883equations,bloch1929quantenmechanik} with Fourier expansions of the periodic displacement amplitudes and material coefficients to obtain a semi-analytical formulation of the dispersion relation. The framework accommodates general compressible hyperelastic strain-energy functions and does not require the initial thickness $H$ to be small relative to the unit cell length. It could also be adapted to investigate surface waves in a periodic half-space by replacing the lower-surface boundary conditions with appropriate decay conditions at depth.

As an illustrative example, we applied the proposed framework to a unit cell consisting of two homogeneous materials and identified the compatibility restrictions required for a piecewise homogeneous pre-deformation. These restrictions show that the material properties and principal stretches cannot all be prescribed independently within the adopted deformation ansatz. The analysis complements previous studies of wave propagation in pre-stressed composite bars and finitely deformed laminates by \citet{parnell2007effective,barnwell2016antiplane,galich2017elastic} by examining deformation compatibility together with the guided modes supported by a layer of finite thickness. For periodic systems with discontinuous material properties, the convergence of Fourier-based solutions depends on the treatment of Fourier products and the formulation of the eigenproblem \citep{li1996use,cao2004convergence}. We therefore assessed the accuracy of the proposed formulation and solution procedure through direct comparisons with COMSOL simulations. These comparisons showed that a truncation order of $N=2$ was sufficient to obtain accurate predictions for the first six dispersion branches over the parameter ranges examined. The model was then used to investigate how material properties, geometry, and pre-stretch influence the dispersion characteristics.

The proposed framework also provides a straightforward way to identify the critical parameter values at which degeneracy points occur in the dispersion diagram. We further explored an approximate extension to cases in which the elastic moduli and Poisson's ratios of the two materials are prescribed independently. An effective thickness $\tilde{h}$ was introduced, and the resulting dispersion predictions were assessed against COMSOL simulations across a range of material and geometrical parameters. The proposed framework offers three main benefits. First, it provides novel insight into how pre-deformation, material contrast, and geometry jointly influence wave propagation in this representative configuration. Second, its semi-analytical predictions can serve as benchmarks for assessing higher-order reduced models and numerical methods. Third, it supports systematic investigations of branch contacts and their possible connections to topological transitions and localized interface states \citep{zak1989berry,xiao2015geometric,yin2018band,chen2021low,carta2026flexural}. Establishing these connections requires further analysis of the Bloch eigenmodes and their topological properties.

The present framework could be extended to problems involving coupled mechanical, electric, and magnetic fields. Nonlinear electroelasticity and magnetoelasticity provide the theoretical basis for incorporating these effects \citep{dorfmann2005nonlinear,dorfmann2005some,dorfmann2014nonlinear}, with the corresponding field equations and interface and boundary conditions included consistently. Studies of electrically controlled dielectric laminates \citep{shmuel2012band} and magnetically actuated soft laminates \citep{alam2025design} demonstrate how applied fields can modify deformation and tune band gaps. Furthermore, the effective-thickness approximation introduced in Section~\ref{Relaxed version of the continuity conditions} shares with homogenization the aim of representing local variations through effective quantities. However, this geometrical averaging rule requires further theoretical justification. A systematic asymptotic analysis would be needed to derive a homogenized model for wave propagation in the present metastructure and establish its range of validity \citep{parnell2006dynamic,craster2010high,nolde2011high,ye2024asymptotic,thbaut2026homogenization}. Finally, the framework could be extended to investigate buckling and stability under compressive loading by identifying standing waves. A relevant precedent is the Bloch-wave analysis developed by \citet{liu2015bloch} to determine primary and secondary bifurcations in film-substrate bilayers. Recently, \citet{fu2024wrinkling} and \citet{shen2026wrinkling} investigated surface wrinkling in substrates coated with periodic films using Euler-Bernoulli beam theory. \citet{fu2027wave} further extended the formulation to a continuum model and investigated wave propagation and surface wrinkling in a periodic half-space composed of incompressible neo-Hookean materials, corresponding to the limits $H\to\infty$ and $\nu=\hat{\nu}=0.5$ in our model. In particular, they imposed an additional traction on the top surface to maintain a homogeneous pre-deformation. In the present work, we relaxed this assumption and showed that an approximate treatment can still capture the main features of wave propagation. It is therefore expected that a similar approximation could be applied to the surface wrinkling problem considered by \citet{fu2027wave} and buckling of periodic beams studied in \citet{adhikari2026spectral}. Although such an approximation sacrifices some mathematical consistency by not resolving the exact nonuniform pre-deformation, it may nevertheless provide sufficiently accurate predictions of the onset of wrinkling for practical engineering purposes.

Finally, we emphasize that the present solution procedure is semi-analytical. Motivated by related asymptotic analysis \citep{bigoni2002statics,fu2027wave}, we could also develop asymptotic expansions near the Brillouin zone center, $k\to0$, and boundary, $k\to0.5$. These expansions could yield explicit expressions for the local dispersion behavior and guide the construction of analytical approximations across the Brillouin zone. The accuracy of such approximations would need to be assessed against the full semi-analytical solution. Experimental investigations are also needed to test the theoretical and numerical predictions and assess their applicability to physical specimens. Related work is currently underway.

\section*{Acknowledgment}\label{Acknowledgment}
This work was supported by grants from the National Natural Science Foundation of China (Project Nos 12372072 and 12472067). 

\appendix
\section{The instantaneous moduli}\label{Appendix-A}

The nonzero components of $ \mathcal{A}_{jilk} $ when the compressible neo-Hookean model \eqref{eq:neo-Hookean} is used are given by
 	\begin{equation}
 	\begin{aligned}
 	&\mathcal{A}_{1111}=\mu \left(\frac{2 \lambda _1 \lambda _2  \nu }{1-2 \nu }+\frac{\lambda _1 }{\lambda _2}+\frac{1}{\lambda _1 \lambda _2}\right),\\&\mathcal{A}_{2222}=\mu \left(\frac{2 \lambda _1 \lambda _2  \nu }{1-2 \nu }+\frac{\lambda _2 }{\lambda _1}+\frac{1}{\lambda _1 \lambda _2}\right),\\&\mathcal{A}_{1122}=\mathcal{A}_{2211}= \mu \frac{2  \nu (2 \lambda _1 \lambda _2 - 1)}{1-2 \nu },\\&\mathcal{A}_{1212}=\mu \frac{\lambda _1}{\lambda _2},\\& \mathcal{A}_{1221}=\mathcal{A}_{2112}=\frac{\mu}{\lambda _1 \lambda _2}-\frac{2\mu \nu(\lambda _1 \lambda _2 - 1)}{1-2\nu},\\& \mathcal{A}_{2121}=\mu \frac{\lambda _2}{\lambda _1}.
    \label{eq:1st-A-Neo-Hookean}
 	\end{aligned}
 	\end{equation}
 
 Similarly, the corresponding components for $\hat{\mathcal{A}}_{jilk}$ can be obtained by replacing $\mu$, $\nu$, $\lambda_1$ by $\hat{\mu}$, $\hat{\nu}$, $\hat{\lambda}_1$ and use its transverse stretch $\hat{\lambda}_2$, which is identical to $\lambda_2$ in Section \ref{Application}.

\section{Derivation of the dispersion relation based on Euler–Bernoulli beam theory}\label{Appendix-B}

In this appendix, we summarize the derivation of the dispersion relation for a periodic Euler-Bernoulli beam, following \citet{lee1990flexural,lee1992flexural,yu2006flexural}. The analysis considers $\Lambda_1=1$ (no pre-stretch), and provides the dispersion relation for flexural waves used for comparison with the continuum model in Section \ref{Euler-Timoshenko theory}.

We consider the same unit cell shown in Figure \ref{fig:model} with period length $L=L_1+L_2$. For beam theory, we only focus on the centerline of the periodic structure. The material properties of the two segments are denoted by $(\mu,\,\nu,\,\rho_0)$ and $(\hat{\mu},\,\hat{\nu},\,\hat{\rho}_0)$. We adopt the same ratios $\alpha$, $\zeta$, and $\gamma$ defined in \eqref{eq:ratio-parameters}. The corresponding Young's moduli for two parts are $E=2\mu(1+\nu)$ and $\hat{E}=2\hat{\mu}(1+\hat{\nu})$. Consistent with the plane-strain setting of the continuum model, the bending stiffnesses per unit out-of-plane width are given by
\begin{equation}
    D=\frac{EH^3}{12(1-\nu^2)}
      =\frac{\mu H^3}{6(1-\nu)},
    \qquad
    \hat{D}=\frac{\hat{E}H^3}{12(1-\hat{\nu}^2)}
      =\frac{\hat{\mu}H^3}{6(1-\hat{\nu})}.
    \label{eq:EB-rigidities}
\end{equation}
Their ratio is therefore determined by
\begin{equation}
    \tau=\frac{\hat{D}}{D}
       =\zeta\frac{1-\nu}{1-\hat{\nu}},
\end{equation}
which reduces to $\tau=\zeta$ when $\hat{\nu}=\nu$.

The internal interface of the unit cell is located at $X_1=L_1$, and the two segments occupy $0<X_1<L_1$ and $L_1<X_1<L$. For transverse displacements, we look for a solution of the form
\begin{equation}
    u_2(X_1,t)=
    w(X_1)\mathrm{e}^{-\mathrm{i}\omega t},\quad
    \hat{u}_2(X_1,t)=
    \hat{w}(X_1)\mathrm{e}^{-\mathrm{i}\omega t},
\end{equation}
where $\omega$ denotes the angular frequency. The Euler-Bernoulli equations then become
\begin{equation}
\begin{aligned}
    Dw''''-\rho_0H\omega^2w&=0,
    \quad0<X_1<L_1,\\
    \hat{D}\hat{w}''''
    -\hat{\rho}_0H\omega^2\hat{w}&=0,
    \quad L_1<X_1<L,
\end{aligned}
\label{eq:EB-governing}
\end{equation}
where primes denote differentiation with respect to $X_1$.

For $\omega>0$, the general solutions of equations \eqref{eq:EB-governing} can be written as
\begin{equation}
\begin{aligned}
    w(X_1)
    &=a_1\cos(qX_1)+a_2\sin(qX_1)
      +a_3\cosh(qX_1)+a_4\sinh(qX_1),\\
    \hat{w}(X_1)
    &=b_1\cos(\hat{q}X_1)+b_2\sin(\hat{q}X_1)
      +b_3\cosh(\hat{q}X_1)+b_4\sinh(\hat{q}X_1),
\end{aligned}
\label{eq:EB-solutions}
\end{equation}
where
\begin{equation}
    q=\left(\frac{\rho_0 H\omega^2}{D}\right)^{1/4},
    \qquad
    \hat{q}
    =\left(\frac{\hat{\rho}_0H\omega^2}{\hat{D}}\right)^{1/4}
    =q\left(\frac{\gamma}{\tau}\right)^{1/4}.
\end{equation}

The eight coefficients in equations \eqref{eq:EB-solutions} are subject to four continuity conditions at the internal interface and four Bloch conditions at the unit cell boundaries. Perfect bonding requires continuity of transverse displacement, rotation, bending moment, and transverse shear force. We then obtain
\begin{equation}
    w(L_1)=\hat{w}(L_1),\quad
    w'(L_1)=\hat{w}'(L_1),\quad
    Dw''(L_1)=\hat{D}\hat{w}''(L_1),\quad
    Dw'''(L_1)=\hat{D}\hat{w}'''(L_1).
\label{eq:EB-interface}
\end{equation}

To impose the boundary conditions, we introduce the mechanical state vector
\begin{equation}
    \mathbf{s}(X_1)=
    \begin{pmatrix}
        w(X_1),&w'(X_1),&Dw''(X_1),&Dw'''(X_1)
    \end{pmatrix}^{\mathsf T},
\end{equation}
with the corresponding hatted quantities used in material $2$. The Floquet theory gives
\begin{equation}
    \mathbf{s}(X_1+L)
    =\mathrm{e}^{\mathrm{i}k L}\mathbf{s}(X_1),
\end{equation}
where $k$ is the wavenumber. Consequently, the four conditions connecting the ends of the unit cell are
\begin{equation}
    \hat{w}(L)=\mathrm{e}^{\mathrm{i}k L} w(0),\quad
    \hat{w}'(L)=\mathrm{e}^{\mathrm{i}k L} w'(0),\quad \hat{D}\hat{w}''(L)=\mathrm{e}^{\mathrm{i}k L} Dw''(0),\quad \hat{D}\hat{w}'''(L)=\mathrm{e}^{\mathrm{i}k L} Dw'''(0).
\label{eq:EB-Bloch}
\end{equation}

Substituting the solutions in \eqref{eq:EB-solutions} into the interface conditions \eqref{eq:EB-interface} and the Bloch conditions \eqref{eq:EB-Bloch} yields a homogeneous linear system for the eight constants $(a_1,\,\ldots,\,a_4,\,b_1,\,\ldots,\,b_4)$. A nontrivial solution exists when the determinant of the coefficient matrix vanishes, giving rise to the dispersion relation. Applying the nondimensionalization introduced in Section~\ref{Application}, we obtain the dispersion curves represented by triangles in Figure~\ref{fig:beam-comparison}(a). 

\bibliographystyle{elsarticle-harv}
\bibliography{refs}

\end{document}